\documentclass[fleqn,usenatbib]{mnras}

\usepackage{newtxtext,newtxmath}

\usepackage[T1]{fontenc}

\DeclareRobustCommand{\VAN}[3]{#2}
\let\VANthebibliography\thebibliography
\def\thebibliography{\DeclareRobustCommand{\VAN}[3]{##3}\VANthebibliography}

\usepackage{graphicx}	
\usepackage{amsmath}	
\usepackage{subcaption}
\usepackage{booktabs,longtable}
\usepackage{lscape}
\usepackage[flushleft]{threeparttable}
\usepackage{orcidlink}
\usepackage{capt-of} 

\title[Panoramic MUSE view of MATLAS dwarf galaxies]{Dwarf galaxies in the MATLAS survey: a panoramic view of star formation and quenching with MUSE}

\author[W. H. L. Lee et al.]{
Winky H. L. Lee \orcidlink{0009-0008-8661-2935} ,$^{1}$\thanks{E-mail: winky.lee@ed.ac.uk (WHLL)}
Rub\'en S\'anchez-Janssen,$^{1,2}$
Francine R. Marleau,$^{3}$
M.~F\"ugenschuh \orcidlink{0000-0002-1216-6003} ,$^{3}$
\newauthor
Macarena G. del Valle-Espinosa \orcidlink{0000-0002-0191-4897} ,$^{4}$
Kenneth J Duncan \orcidlink{0000-0001-6889-8388} ,$^{1}$
Pierre-Alain Duc,$^{5}$
Patrick R. Durrell \orcidlink{0000-0001-9427-3373} ,$^{6}$
\newauthor
Eric Emsellem,$^{7,8}$
Jérémy Fensch,$^{8}$
Rebecca Habas \orcidlink{0000-0002-4033-3841} ,$^{9}$
Nick Heesters,$^{10}$
Sungsoon Lim \orcidlink{0000-0002-5049-4390} ,$^{11,12}$
\newauthor
Oliver Müller,$^{10}$
Sanjaya Paudel,$^{13}$
Eric W. Peng,$^{14}$
and Mélina Poulain$^{15}$\\
$^{1}$Institute for Astronomy, University of Edinburgh, Royal Observatory, Edinburgh EH9 3HJ, UK\\
$^{2}$Isaac Newton Group of Telescopes (ING), E-38700 Santa Cruz de La Palma, Canary Islands, Spain\\
$^{3}$Universit\"at Innsbruck, Institut f\"ur Astro- und Teilchenphysik, Technikerstr. 25/8, 6020 Innsbruck, Austria\\
$^{4}$Space Telescope Science Institute, 3700 San Martin Drive, Baltimore, MD 21218, USA\\
$^{5}$Université de Strasbourg, CNRS, Observatoire astronomique de Strasbourg, UMR 7550, F-67000 Strasbourg, France\\
$^{6}$Department of Physics, Astronomy, GIS, and Environmental Sciences, Youngstown State University, Youngstown, OH 44555, USA\\
$^{7}$European Southern Observatory, Karl-Schwarzschild-Stra$\beta$e 2, 85748 Garching, Germany \\
$^{8}$Univ Lyon, Univ Lyon1, ENS de Lyon, CNRS, Centre de Recherche Astrophysique de Lyon UMR5574, F-69230 Saint-Genis-Laval, France \\
$^{9}$INAF – Osservatorio Astronomico d’Abruzzo, Via Maggini, 64100 Teramo, Italy \\
$^{10}$Institute of Physics, Laboratory of Astrophysics, Ecole Polytechnique Fédérale de Lausanne (EPFL), Observatoire de Sauverny, 1290 Versoix, Switzerland \\
$^{11}$Division of Science Education, Kangwon National University, Chuncheon 24341, Republic of Korea\\
$^{12}$Kangwon National University Research Institute for Mathematical Sciences, Chuncheon 24341, Republic of Korea\\
$^{13}$Department of Astronomy \& Center for Galaxy Evolution Research, Yonsei University, Seoul 03722, Republic Of Korea \\
$^{14}$NSF NOIRLab, 950 N. Cherry Avenue, Tucson, AZ 85719, USA \\
$^{15}$Space physics and astronomy research unit, University of Oulu, Pentti Kaiteran katu 1, FI-90014 Oulu, Finland
}

\date{Accepted XXX. Received YYY; in original form ZZZ}

\pubyear{\the\year{}}

\begin{document}
\label{firstpage}
\pagerange{\pageref{firstpage}--\pageref{lastpage}}
\maketitle

\begin{abstract}
We present integral-field spectroscopic (IFS) observations with VLT/MUSE of 74 dwarf galaxies selected from the MATLAS photometric survey, which targets nearby (10--45 Mpc) massive early-type galaxies in low- to intermediate-density environments.
Unlike single-aperture spectroscopy, IFS coverage of the full galaxy body allows us to measure total star-formation rates without aperture correction.
We successfully measure recessional velocities for 65 of the 74 galaxies, confirming 51 as MATLAS-MUSE satellites.
Among the 51 dwarfs, we detect H$\alpha$ emission in 12 galaxies and derive a quenched fraction of $\sim$90\% (specific star formation rate $< 10^{-11}\,\mathrm{yr^{-1}}$), although star-forming dwarfs may be under-represented in our sample.
The star-forming gas is frequently offset from and/or more extended than the stellar body, and the star-forming satellites show tentatively distinct morphology and kinematics in their gas compared to background star-forming dwarfs, which display more extended star formation and ordered, disc-like rotation.
The two populations are not matched in stellar mass, distance, or environment, so this distinction awaits confirmation with a controlled comparison sample.
Within our satellite sample, we find no significant difference between star-forming and quiescent galaxies in their phase-space position with respect to nearby massive galaxies, or in their local galaxy density. However, all satellites in the densest local environments lack H$\alpha$ emission, which may be indicative of more efficient quenching. 
Spatially resolved stellar population mapping at higher signal-to-noise will be required to fully constrain the star formation histories and confirm the origin of the offset ionised gas in individual systems.
\end{abstract}

\begin{keywords}
galaxies: dwarf -- galaxies: star formation -- galaxies: kinematics and dynamics -- galaxies: groups: general -- galaxies: evolution
\end{keywords}



\section{Introduction}

Dwarf galaxies are the most numerous galaxies in the Universe \citep[e.g.][]{fergusonDwarfEllipticalGalaxies1994,wrightGalaxyMassAssembly2017,martinFormationEvolutionLowsurfacebrightness2019}.
Traditionally defined as systems with stellar masses $M_* \lesssim 10^9\,\mathrm{M_\odot}$ \citep{bullockSmallScaleChallengesLCDM2017}, they dominate the galaxy population by number across cosmic time, 
and therefore play a critical role in testing galaxy formation models and the predictions of $\Lambda$CDM on small scales. 



Known as the morphology-density relation, the properties of a galaxy depend on its environment.
In dense regions, the population is dominated by early-type galaxies (ETGs) with little ongoing star formation, and star-forming late-type galaxies (LTGs) become progressively more common towards lower densities \citep[e.g.][]{oemlerSystematicPropertiesClusters1974,dresslerGalaxyMorphologyRich1980}.
Dwarf galaxies also follow the same relation, in an even more extreme way. 
Early-type dwarfs cluster strongly around massive galaxies in groups and clusters \citep{binggeliStudiesVirgoCluster1987}, and isolated quenched dwarfs are almost absent \citep{gehaSTELLARMASSTHRESHOLD2012}.

Using the spectroscopic sample derived from the Sloan Digital Sky Survey Data Release 8 \citep[SDSS DR8;][]{aiharaEighthDataRelease2011}, \citet{gehaSTELLARMASSTHRESHOLD2012} found no quenched galaxies with $7 < \log_{10}(M_*/\mathrm{M_\odot}) < 9$ beyond 1.5 Mpc of a massive host.
This result is widely read as evidence that dwarfs in this mass range cannot quench without external help.
Models support the same picture, with \citet{fillingham_taking_2015,fillingham_under_2016} finding that environmental stripping becomes increasingly efficient below $M_* \sim 10^{8-9}\,\mathrm{M_\odot}$.
However, the SDSS sample is limited in both depth and surface brightness, and the faint, red and diffuse systems are likely to fall below those limits.
Deeper surveys have since found quenched dwarfs in the field in non-negligible numbers, with \citet{proleQuiescentFractionIsolated2021} reporting that $26 \pm 5$\% of isolated local low-surface-brightness galaxies are quiescent and \citet{kavirajQuenchingStarFormation2025} finding that half the red dwarfs in their sample lie outside the virial radius of any massive galaxy.
While these show the environment might not be the only route to quenching at these masses, the quenched fraction still rises with local density. 
The open question is therefore how much environment contributes in different density regimes.

Environmental processes leave a spatial imprint on galaxies. 
Galaxy-galaxy interaction, mergers, and galaxy harassment \citep[e.g.][]{toomreGalacticBridgesTails1972,mooreMorphologicalTransformationGalaxy1998} can affect both the stellar and gaseous components. 
Hydrodynamical processes like ram pressure \citep{gunnInfallMatterClusters1972,boselliRamPressureStripping2022} and gas accretion \citep{keresHowGalaxiesGet2005} can provide/remove and redistribute gas within the galaxy.
Starvation \citep[e.g.][]{larsonEvolutionDiskGalaxies1980,baloghOriginStarFormation2000} shuts off the external supply without rearranging the gas already present, but it can be inferred from the star-formation history and the absence of morphological signature \citep{boselliRamPressureStripping2022}.

Integral-field spectroscopy (IFS) offers two distinct advantages for this problem. 
First, it preserves the spatial information, so the environmental signature that separates one mechanism from another survives the measurement instead of being averaged into a single number. 
Second, it covers the galaxy in full, so the emission-line flux can be summed over the whole body with no aperture correction. 
The second gain matters most for low-surface-brightness dwarfs, where the emission is faint and, as we show below, frequently lies well away from the photometric centre, and would therefore be missed or heavily undercounted by a centred fibre or slit.

Over the past decade, the development of wide-field and multiplexed integral-field units has enabled efficient spatially resolved spectroscopic surveys of statistically significant galaxy samples. 
Several large IFS programmes now include substantial numbers of low-mass systems.
The MaNGA Dwarf galaxy (MaNDala; \citealt{cano-diazSDSSIVMaNGAMaNGA2022}), drawn from the SDSS-IV MaNGA survey \citep{bundyOverviewSDSSIVMaNGA2015}, provides the largest homogeneous sample of dwarf galaxies observed with IFS to date, comprising 136 systems with $10^{7.5} \lesssim M_* \lesssim 10^9,\mathrm{M_\odot}$ over distances of 0.9–143 Mpc. 
The Dwarf Galaxy Integral-field Survey (DGIS; \citealt{liDwarfGalaxyIntegralfield2026}) includes 63 nearby dwarfs ($M_* < 10^9\,\mathrm{M_\odot}$) selected from the Spitzer Local Volume Legacy survey \citep{daleSpitzerLocalVolume2009}, spanning distances of 0.44 – 11.4 Mpc.

Other wide-field surveys, although not exclusively focused on dwarfs, cover a broad stellar mass range that includes the dwarf regime.
The Sydney–AAO Multi-object Integral-field spectrograph survey (SAMI; \citealt{croomSydneyAAOMultiobjectIntegral2012}) covers stellar masses from $\sim10^7$ to $10^{12}\,\mathrm{M_\odot}$ across environments ranging from the field to massive clusters. 
The CALIFA survey \citep{sanchezCALIFACalarAlto2012} includes an extension programme targeting several dozen nearby dwarf galaxies ($9 < D < 40$ Mpc). 
AMUSING++ \citep{lopez-cobaAMUSINGNearbyGalaxy2020}, largely based on MUSE observations, compiles nearby galaxies from multiple projects and includes systems down to $M_* \sim 10^8\,\mathrm{M_\odot}$ over $0.0002 < z < 0.1$.
In addition, targeted IFS studies have focused on specific dwarf populations, such as blue compact galaxies \citep{cairosMappingPropertiesBlue2010,cairosVIMOSIntegralField2015} and nearby starburst dwarfs (DWALINE; \citealt{marascoShakenNotExpelled2023}).

Collectively, these surveys have greatly expanded the sample of galaxies with spatially resolved spectroscopy across a variety of morphologies and environments (see \citealt{sanchezSpatiallyResolvedSpectroscopic2020} for a comprehensive review). 
However, most available datasets are environmentally heterogeneous and were not designed to systematically probe dwarf galaxies within a well-defined environment. 
To isolate environmental effects from different environments, statistically significant samples within controlled environments are required.

The Mass Assembly of early-Type GaLAxies with their fine Structures (MATLAS; \citealt{ducATLAS3DProjectXXIX2015}) survey targeted nearby massive ETGs within $10 < D < 45\,\mathrm{Mpc}$, with the majority residing in galaxy groups and a small fraction being isolated. 
Deep imaging from MATLAS uncovered a substantial population of 2210 dwarf galaxies surrounding these hosts \citep{habasNewlyDiscoveredDwarf2020}, some of which were previously unidentified.
The MATLAS dwarf catalogue therefore samples low-mass galaxies in a low- to moderate-density environment.
However, the catalogue is primarily photometric, and without spectroscopic confirmation, distances, kinematics, and spatially resolved physical properties remain uncertain.

In this work, we present integral-field spectroscopic observations of 74 dwarf galaxies selected from the MATLAS catalogue.
An earlier study by \citet{heestersRadialVelocitiesStellar2023} analysed 56 of these systems, focusing on their radial velocities and stellar populations.
\citet{mullerDwarfGalaxiesMATLAS2025} analysed an additional 9 galaxies in the same manner, with a focus on the plane-of-satellite problem.
Here, we expand the sample by 9 additional galaxies and, crucially, inspect the integrated and resolved ionised gas properties for all 74 galaxies.
The paper is organised as follows. In Sec.~\ref{sec:data}, we describe the MATLAS survey, our sample selection, data, and the spectral fitting method. We present the derived integrated and spatially resolved gas properties in Sec.~\ref{sec:result_int} and Sec.~\ref{sec:result_spatial}, and investigate the relation with the environment in Sec.~\ref{sec:env}. Finally, we summarise our key findings in Sec.~\ref{sec:conclusion}.
We adopt cosmological parameters $\Omega_\Lambda = 0.7$, $\Omega_M = 0.3$, and  $H_0 = 70\,\mathrm{km\,s^{-1}\,Mpc^{-1}}$.

\section{Data and Methodology}
\label{sec:data}

\subsection{The MATLAS dwarf galaxy candidate sample}
\label{subsec:MATLAS}

MATLAS is a deep optical imaging survey and an extension of the ATLAS$^{\mathrm{3D}}$ project \citep{cappellariATLAS3DProjectVolumelimited2011}, which aims to construct a complete, volume-limited sample of ETGs in the nearby Universe ($z < 0.01$) to study their morphology and kinematics in the context of galaxy evolution.
The ATLAS$^{\mathrm{3D}}$ parent sample includes all galaxies, both ETGs and LTGs, satisfying the following criteria: distances in the range $10 < D   < 45$ Mpc, declinations $|\delta - 29^\circ| < 35^\circ$, galactic latitudes $b > 15^\circ$, and $K$-band absolute magnitudes $M_K < -21.5$. 
From this parent sample, 260 elliptical and lenticular galaxies with morphologies confirmed by the ATLAS$^{\mathrm{3D}}$ team were selected to form the final ETG sample.

The MATLAS survey, together with the Next Generation Virgo Cluster Survey \citep[NGVS;][]{ferrareseNextGenerationVirgo2012}, provides deep optical imaging designed to probe low-surface-brightness structures in the outskirts of nearby massive ETGs in the ATLAS$^{\mathrm{3D}}$.
NGVS targets the ETGs within the Virgo Cluster. 
MATLAS instead focuses on systems outside Virgo, imaging 150 low- to moderate-density fields that contain 180 ETGs and 55 LTGs.

MATLAS observations were obtained using MegaCam on the Canada–France–Hawaii Telescope (CFHT) in the $g$, $r$, and $i$ bands, with additional $u$-band imaging for targets within $D < 20$ Mpc. 
Each MATLAS field, centred on an ETG, covers an area of approximately $1.15^\circ \times 1.15^\circ$, roughly matching the virial radius of the ETG, and may contain additional ETGs and LTGs.
The imaging reaches a surface brightness limit of $\sim 28.5~\mathrm{mag\,arcsec^{-2}}$ in the $g$ band, deep enough to reveal low-surface-brightness features around the target ETGs.
Through a combination of visual inspection of these features and semi-automated techniques, \citet{habasNewlyDiscoveredDwarf2020} identified 2210 dwarf satellite candidates, whose structural parameters were subsequently derived and presented in \citet{poulainStructureMorphologyMATLAS2021}.
\citet{habasNewlyDiscoveredDwarf2020} also classified each candidate visually as a dwarf elliptical (dE) or dwarf irregular (dIrr); the catalogue is dE-dominated, with dIrr making up only 26.6\% of the full sample. Such morphological classifications are inherently uncertain for faint, low-surface-brightness systems, particularly those with ongoing star formation.

\subsection{MUSE observations}
\label{subsec:muse}

In this work, 74 galaxies were selected from the MATLAS survey for follow-up IFS observations with the Multi-Unit Spectroscopic Explorer (MUSE; \citealt{baconMUSESecondgenerationVLT2010}) at the Very Large Telescope (VLT) of the European Southern Observatory (ESO).
The sample was assembled over 12 separate proposals spanning multiple observing periods (ID: 0103.B-0635, 106.21A1, 108.2214, 109.22ZV, 109.22ZW, 110.23QF, 111.24KK, 111.24KF, 111.24KC, 112.25GP, 112.25GM, and 113.26D4; PI: Marleau).
The proposals addressed four distinct scientific goals: dedicated observations of ultra-diffuse galaxies, with results presented in \citet{mullerDwarfGalaxiesMATLAS2021}; a characterisation of globular cluster systems in MATLAS dwarf galaxies; a search for planes of satellites \citep{mullerDwarfGalaxiesMATLAS2025}; and a random selection of additional dwarf galaxies meeting a fixed set of criteria.
Targets in this last category were drawn from MATLAS dwarf galaxies with an average surface brightness $\langle\mu_\mathrm{e,g}\rangle \lesssim 25.5\ \mathrm{mag\ arcsec}^{-2}$ in the $g$ band and an effective radius $R_\mathrm{eff} > 3$ arcsec, with a further declination cut applied to ensure visibility from the VLT.

\begin{figure}
	\includegraphics[width=\columnwidth]{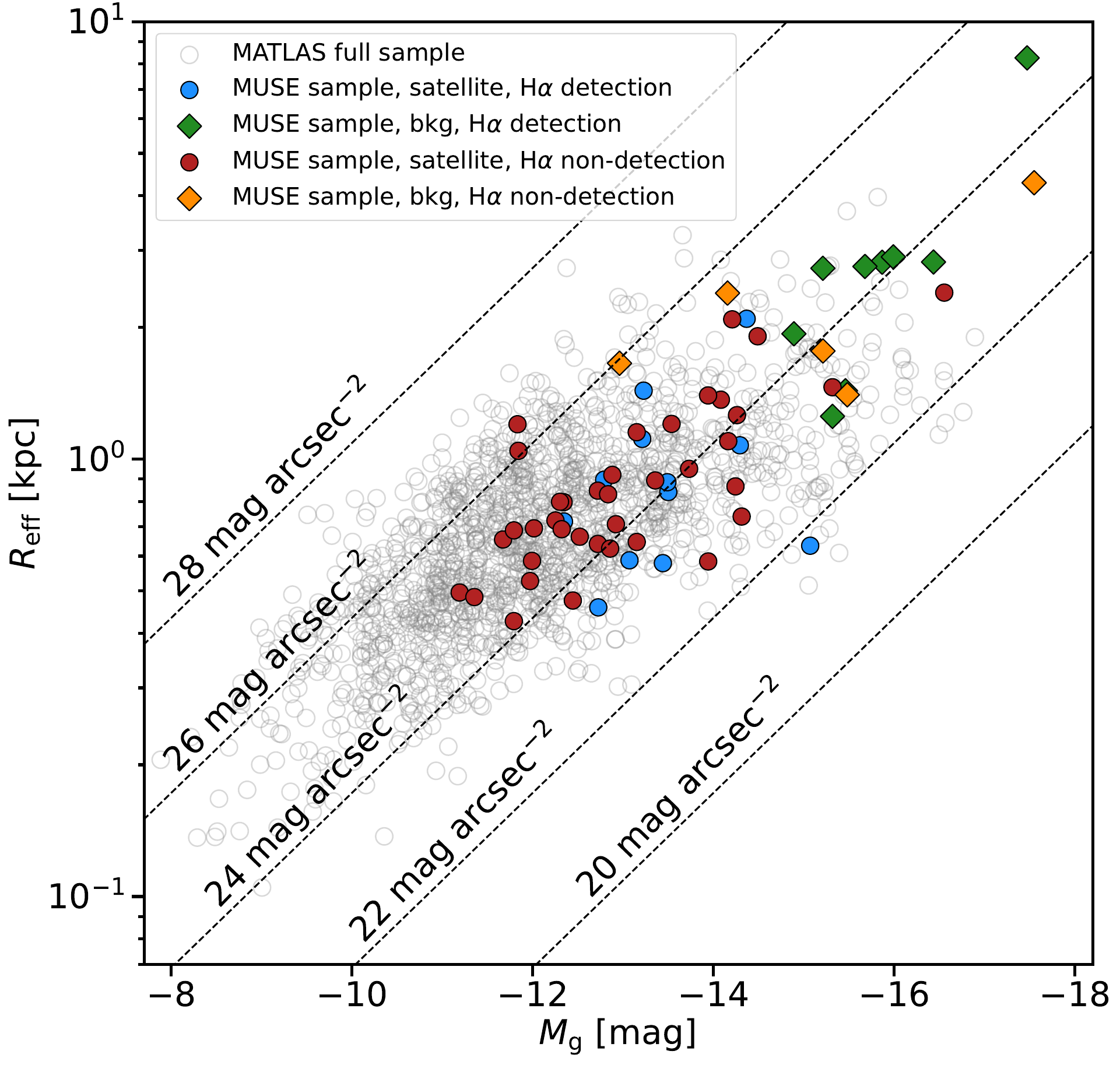}
    \caption{Our sample of 65 dwarf galaxies with reliable recessional velocity measurements observed with MUSE, separated into MATLAS-MUSE satellites with H$\alpha$ detection (blue circles), background dwarfs with H$\alpha$ detection (green diamonds), MATLAS-MUSE satellites without H$\alpha$ detection (red circles) and quiescent background dwarfs without H$\alpha$ detection (yellow diamonds), overlaid on the full MATLAS catalogue (empty grey circles). 
    The derivation of the physical quantities and the definition of background galaxies are explained in Sec.~\ref{sec:result_int}.}
    \label{fig:reff_vs_mag}
\end{figure}

Together, these proposals make up the full assembled sample of 74 galaxies.
\citet{heestersRadialVelocitiesStellar2023} and \citet{mullerDwarfGalaxiesMATLAS2025} have already presented integrated stellar properties for 65 of the 74 dwarfs in our sample.
The remaining nine galaxies, MATLAS-6, 177, 262, 1485, 1779, 1938, 1942, 2208 and 2209, are newly observed here.
The distribution of the sample in the size–luminosity plane is illustrated in Fig.~\ref{fig:reff_vs_mag}.
The derivation of the physical quantities shown in the figure, and the definition of background galaxies, are described in Sec.~\ref{sec:result_int}.

The observing strategy and data reduction follow the same methodology described by \citet{heestersRadialVelocitiesStellar2023}, 
here we summarise the key elements for completeness.
The observations were carried out in wide-field mode, with an average seeing of $\sim$1.0 arcsec.
The MUSE field of view is $1\times1~\mathrm{arcmin}^2$, with a spatial sampling of $0.2\times0.2~\mathrm{arcsec}^2$ per pixel.
All targets satisfy $2R_\mathrm{eff} < 1~\mathrm{arcmin}$ and therefore comfortably fit within the field of view.
The spectral range spans from 4750 to 9350 \r{A}, with a spectral resolving power of $R \approx 2600$ at the H$\alpha$ line. 
The total integration time for each galaxy was 2700~s.
The MUSE/VLT datacubes were reduced by the ESO pipeline\footnote{See \href{https://www.eso.org/observing/dfo/quality/PHOENIX/MUSE/processing.html}{https://www.eso.org/observing/dfo/quality/PHOENIX/MUSE/\newline processing.html}}, which included bias and flat-field correction, astrometric calibration, sky subtraction, and wavelength and flux calibration.
We applied the Zurich Atmosphere Purge \citep[\texttt{ZAP};][]{sotoZAPEnhancedPCA2016} to the reduced MUSE datacubes to improve the removal of residuals from airglow emission.

\subsection{Methods}

We investigated the properties of the ionised gas in our dwarf galaxy sample through a systematic analysis of their emission lines. 
Accurate measurement of emission-line fluxes requires spectral modelling to account for the underlying stellar continuum and absorption features.
As a result, our analysis proceeded in two main steps, first optimising the spatial binning for the stellar continuum and then separately re-optimising it for the ionised gas, following the strategy adopted by the PHANGS-MUSE survey \citep{emsellemPHANGSMUSESurveyProbing2022}.
Firstly, we modelled the stellar continuum using full-spectrum fitting.
This was performed either on spatially binned spaxels or on an integrated spectrum extracted within an elliptical aperture for systems with low signal-to-noise ratio (S/N) spectra.
Secondly, we obtained a pure gas cube by subtracting the stellar model from the datacube.
We extracted the emission-line properties from the pure gas cube using a separate tessellation optimised for gas kinematics, which preserved finer spatial resolution than the continuum fitting.
We fitted the emission lines in each spatial bin to derive local gas properties and constructed integrated gas spectra to measure global quantities, such as star-formation rates and metallicities. 
Detailed descriptions of the stellar continuum and emission-line fitting procedures are provided in Secs.~\ref{subsubsec:ppxf_star} and~\ref{subsubsec:ppxf_gas}, respectively. Figs.~\ref{fig:demo_spec_high_SN} and~\ref{fig:demo_spec_low_SN} show examples of the spatial binning and extracted spectra for galaxies with high and low continuum S/N, respectively.


\subsubsection{Spectral fitting of the stellar continuum}
\label{subsubsec:ppxf_star}

Before extracting the spectra to fit the stellar continuum, the cubes were cleaned for foreground stars and background galaxies. 
This was done through visual inspection of the MATLAS and DESI Legacy Survey \citep{deyOverviewDESILegacy2019} optical images. 
Foreground stars were recognised by their point-like morphology. 
Since globular clusters can appear point-like and risk being mistaken for foreground stars, this step was performed with caution: point-like sources were cross-matched against the globular clusters in \citet{mullerDwarfGalaxiesMATLAS2021} and \citet{marleauDwarfGalaxiesMATLAS2024}, and any matches were excluded from the mask.
Background galaxies were identified via extended structure and spectral features significantly redshifted relative to the target dwarf. 
A binary mask was then applied to the cube to exclude the affected spaxels from the analysis.
For MATLAS-1781, due to the unique position of the foreground star, we applied a different treatment (Sec.~\ref{subsubsec:ppxf_gas}).

We extracted spectra either from spatially resolved bins or from an integrated aperture, depending on the S/N of the galaxy. 
For galaxies with sufficiently high S/N (MATLAS-10, 218, 445, 553, 642, 992, 1476, 1486, 1938, 1942, 2019 and 2098), 
we performed spatial binning using the \texttt{PowerBin} routine \citep{cappellariPowerBinFastAdaptive2025}. 
An example of the binning of MATLAS-10 is provided in the top-left panel of Fig.~\ref{fig:demo_spec_high_SN}.
This algorithm is designed to mitigate the occurrence of non-convex or disconnected bins in the standard Voronoi-tessellation method \citep{cappellariAdaptiveSpatialBinning2003}.
For the analysis of the continuum, we only kept spaxels with S/N $>$ 1 in the 5600--5800 \r{A} rest-frame wavelength window, and we targeted a minimum S/N = 20 for the resulting bins.

For galaxies with insufficient S/N to support spatial binning, we obtained an integrated spectrum by drawing an elliptical aperture (Fig.~\ref{fig:demo_spec_low_SN}) centred on each galaxy.
The aperture geometry was defined by the effective radius ($R_\mathrm{eff}$), axis ratio ($b/a$), and position angle from \citet{poulainStructureMorphologyMATLAS2021}.
Following \citet{heestersRadialVelocitiesStellar2023}, we varied the aperture semi-major axis and adopted the value that maximised the S/N within the 5600--5800 \r{A} window for the extraction and subsequent analysis.

The resulting integrated spectra from the bins or the aperture were then fitted using the penalised pixel-fitting (\texttt{pPXF}) algorithm \citep{cappellariParametricRecoveryLineofSight2004,cappellariImprovingFullSpectrum2017,cappellariFullSpectrumFitting2023}, which is a standard full spectral fitting method to extract stellar and gas properties by considering the observed spectrum as a linear combination of spectral templates and emission lines.
Employing the approach adopted in the literature \citep[e.g.][]{emsellemUltradiffuseGalaxyNGC2019,mullerPropertiesDwarfSpheroidal2021,fahrionNuclearStarCluster2022,delvalle-espinosaSpatiallyResolvedChemodynamics2023}, we employed single stellar population (SSP) models from the E-MILES library \citep{vazdekisUVextendedEMILESStellar2016} with Padova isochrones \citep{girardiEvolutionaryTracksIsochrones2000} and a \citet{salpeterLuminosityFunctionStellar1955} initial mass function (IMF).
In the \texttt{pPXF} setup, we used a multiplicative polynomial of degree 12, an additive polynomial of degree 8, and a regularisation parameter of 1/0.19 to ensure a smooth and physically meaningful star formation history.
Besides the stellar templates from the E-MILES library, we simultaneously fitted six Gaussian emission line templates: H$\beta$, {[OIII]$\lambda\lambda$4959, 5007}, {[OI]$\lambda\lambda$6302, 6366}, H$\alpha$, {[NII]$\lambda\lambda$6548, 6584}, and {[SII]$\lambda\lambda$6718, 6733}.
We applied the spectral line spread function (LSF) from \citet{baconMUSEHubbleUltra2017} to the template to match the instrumental LSF. 
The emission-line component was allowed to have a different velocity from the stellar component.

\subsubsection{Fitting the gaseous emission}
\label{subsubsec:ppxf_gas}

After we modelled the stellar continuum, we rescaled the best-fitting stellar continuum models for each spaxel to match the continuum level in that spaxel. 
Then we subtracted the stellar continuum models from the datacubes to obtain pure gas cubes.
Similar to Sec.~\ref{subsubsec:ppxf_star}, we applied spatial binning with \texttt{PowerBin} to the pure gas cubes. 
Spaxels with S/N $>$ 3 in the rest-frame wavelength range 6550--6580 \r{A} were selected, and the tessellation targeted a minimum S/N of 10 per bin.
Once the bins were defined, emission-line fitting was performed on the pure gas cubes using the same Gaussian emission line templates mentioned in Sec.~\ref{subsubsec:ppxf_star}.

The binned gas spectra were then fitted using \texttt{pPXF}.
The gas kinematics and emission-line fluxes were allowed to vary freely. 
We adopted an additive polynomial of degree 0 to model any residual continuum. 
From these fits, we derived spatially resolved emission-line fluxes and gas kinematics (Sec.~\ref{sec:result_spatial}).

Although spatially resolved gas-phase metallicity measurements are desirable, the S/N of the key diagnostic emission lines other than H$\alpha$ is insufficient in individual bins for reliable metallicity determinations (see Fig.~\ref{fig:demo_spec_low_SN}).
We therefore focus on integrated star-formation rate and gas-phase metallicities.

\begin{figure*}
    \centering
    \includegraphics[width=\textwidth]{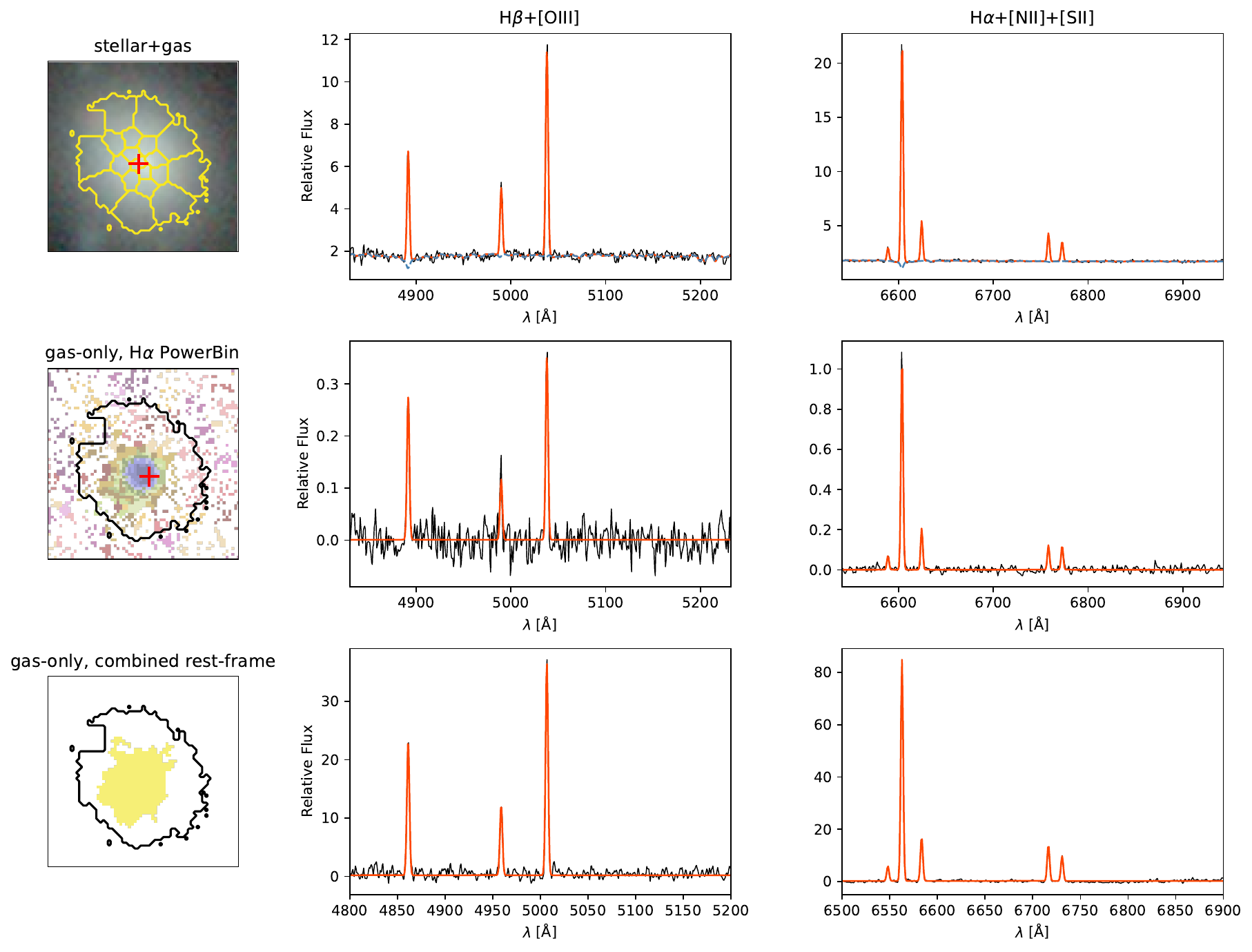}
    \caption{
    Illustration of the spatial binning and spectral fitting procedure for the stellar continuum and ionised gas, using MATLAS-10 as an example of a high-continuum S/N galaxy.
    Left panel: 
    (top) spatial binning of the datacube according to the stellar continuum S/N in the rest-frame wavelength range 5600--5800 \AA, returned by \texttt{PowerBin}, overlaid on a $grz$ composite image from the DESI Legacy Imaging Surveys. 
    The square notch near the top-left is due to the mask applied for a background object; 
    (middle) spatial binning of the pure-gas cube according to the H$\alpha$ emission S/N, returned by \texttt{PowerBin};
    (bottom) combined H$\alpha$ bin, obtained by combining the individual bins after removing isolated bins and low S/N bins. 
    The black outline in the middle and bottom bin maps indicates the outer border of the stellar continuum binning region.
    Right panel: corresponding integrated spectra (black solid line) with the best-fitting \texttt{pPXF} models (red solid line) and stellar continuum model (blue dashed line; top row only). The bin for which the integrated spectrum is shown is indicated by the red cross in the bin map, if the bin map contains more than one bin. 
    The spectra are normalised by the H$\alpha$ flux from the middle row.
    }
    \label{fig:demo_spec_high_SN}
\end{figure*}

\begin{figure*}
    \centering
    \includegraphics[width=\textwidth]{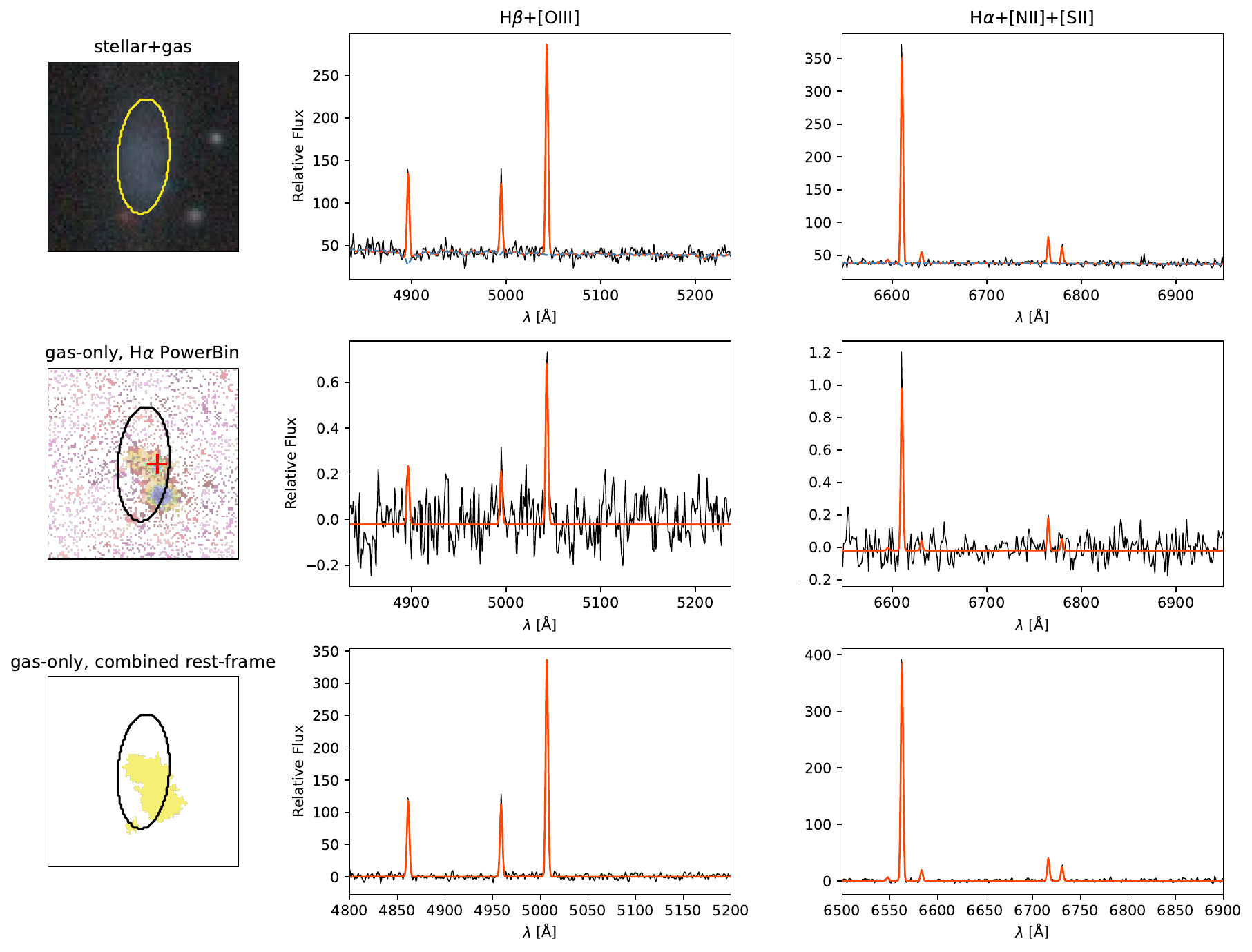}
    \caption{
    Same as Fig.~\ref{fig:demo_spec_high_SN}, but with MATLAS-29 as an example of a low-continuum S/N galaxy.
    Due to the low-continuum S/N, the stellar continuum fit was performed on the integrated spectra obtained from an elliptical aperture optimised for continuum S/N. 
    Note the significant improvement in the S/N of the blue emission lines (e.g.\, H$\beta$, [O\,\textsc{iii}]) in the integrated gas spectrum from the combined H$\alpha$ bin.
    }
    \label{fig:demo_spec_low_SN}
\end{figure*}

To construct the integrated gas spectra, all spaxels were first shifted to the rest frame using the gas velocities obtained from the \texttt{pPXF} fits.
We then defined a combined H$\alpha$ bin by combining all bins with H$\alpha$ line S/N $> 3$ and removing spaxels with poor spatial connectivity, specifically excluding isolated groups containing fewer than 20 spaxels.
Examples of this cleaning result are shown in the bottom panel of Figs.~\ref{fig:demo_spec_high_SN} and ~\ref{fig:demo_spec_low_SN}. 
The resulting integrated spectra were fitted using the same \texttt{pPXF} configuration mentioned above.
The H$\beta$ and {[OIII]$\lambda\lambda$4959, 5007} lines have clearly become more prominent in the integrated gas spectra from the combined bin.


\subsubsection{MATLAS-1781}
\label{subsubsec:ppxf_1781}

For MATLAS-1781, a special treatment was required due to the presence of a bright foreground star on the eastern side of the galaxy.
Unlike the foreground objects encountered in other datacubes, this star is sufficiently close and extended across the galaxy that it contaminates a substantial fraction of the spaxels.
We therefore performed a dedicated \texttt{pPXF} fit to the stellar spectrum of the foreground star, rescaled the resulting continuum model per spaxel as in Sec.~\ref{subsubsec:ppxf_gas}, and subtracted it only from spaxels affected by the star.
This footprint was additionally excluded from the spatial binning used in the stellar continuum fit (Sec.~\ref{subsubsec:ppxf_star}), before the cube was carried forward through the standard analysis described above.
This approach allows us to reliably recover the underlying ionised gas emission across the affected region.
The spectra extracted from different procedures for MATLAS-1781 are shown in Fig.~\ref{fig:1781}.

\subsubsection{Uncertainty estimation}

Following \citet{heestersRadialVelocitiesStellar2023}, we estimated the errors for the derived kinematic and emission line fluxes by running a Monte Carlo (MC) simulation.
Using the best fit as a baseline, we generated $N = 100$ realisations by randomly adding or subtracting the residual from the best fit model.
Then, we re-ran \texttt{pPXF} for the newly generated spectra to obtain a new set of kinematics and fluxes. 
The standard deviations of the recovered parameters from the 100 realisations were adopted as the 1$\sigma$ uncertainty.

\subsection{Extinction correction}
\label{subsec:dust}

The Milky Way foreground extinction was corrected using the results from \citet{schlaflyMEASURINGREDDENINGSLOAN2011}. 
For galaxies with emission lines, the measured line fluxes were corrected for dust attenuation from the interstellar medium (ISM) of the dwarfs. 
First, we determined the observed flux ratio of H$\alpha$ and H$\beta$ and used it to determine the internal $E(B-V)$. 
Internal dust attenuation was then corrected using the \citet{calzettiDustContentOpacity2000} attenuation law with $R_V = 4.05$, assuming an intrinsic ratio of 2.86 based on Case-B recombination \citep{osterbrockAstrophysicsGaseousNebulae2006}. 
Since the H$\beta$ line has insufficient S/N in individual bins, we adopted the simplifying assumption that there is no spatial gradient in $E(B-V)$ within a galaxy, such that the internal $E(B-V)$ value was derived from the line ratio of the integrated gas spectrum obtained from the combined bin.

For MATLAS-445 and 2208, which are part of our low-specific-star-formation-rate (sSFR) subsample (Sec.~\ref{subsec:sfa}), the H$\beta$ line is too weak to yield a reliable measurement, even in the combined bin of the pure-gas cube. For these two galaxies, we instead used the median internal $E(B-V)$ of the rest of the sample for the extinction correction.

\section{Integrated properties of the star-forming gas}
\label{sec:result_int}

In this section, we present the results of our analysis based on the fitting of integrated gas spectra from the combined H$\alpha$ bin, and compare them with literature samples. 
In Sec.~\ref{subsec:dwarf_vel}, we present the recessional velocities obtained from the spectral fitting and the updated distance and stellar mass estimates. 
Then, we assign a massive galaxy as the host candidate of the dwarf and update the distance and stellar mass estimates in Sec.~\ref{subsec:dwarf_host_dist_mass}.
Next, we study the properties of ionised gas and and argue that the dominant ionisation mechanism is star-formation in Sec.~\ref{subsec:ionising_mechanisms}, then we estimate the star-formation rates in Sec.~\ref{subsec:sfa}.
Lastly, we estimate the gas-phase metallicity of the star-forming galaxies using the strong-line method in Sec.~\ref{subsec:metal}.

Throughout this section, we compare our results against literature samples drawn from large IFS surveys, which allows for a direct comparison without the need for aperture corrections.
Our main comparison sample is the compilation of 8177 galaxies presented by \citet{sanchezSpatiallyResolvedSpectroscopic2020}, drawn from four major IFS surveys: AMUSING++ \citep{galbanyCharacterizingEnvironmentsSupernovae2016}, CALIFA \citep{sanchezCALIFACalarAlto2012}, MaNGA \citep{bundyOverviewSDSSIVMaNGA2015}, and SAMI \citep{croomSydneyAAOMultiobjectIntegral2012}.
We supplement this general galaxy population with more recent IFS surveys that specifically target dwarf galaxies, namely the Dwarf Galaxy Integral-field Survey (DGIS; \citealt{liDwarfGalaxyIntegralfield2026}) and the MaNGA Dwarf Galaxy Survey (MaNDala; \citealt{cano-diazSDSSIVMaNGAMaNGA2022}).


\subsection{Recessional velocities of the MATLAS-MUSE dwarfs}
\label{subsec:dwarf_vel}

\begin{figure}
	\includegraphics[width=\columnwidth]{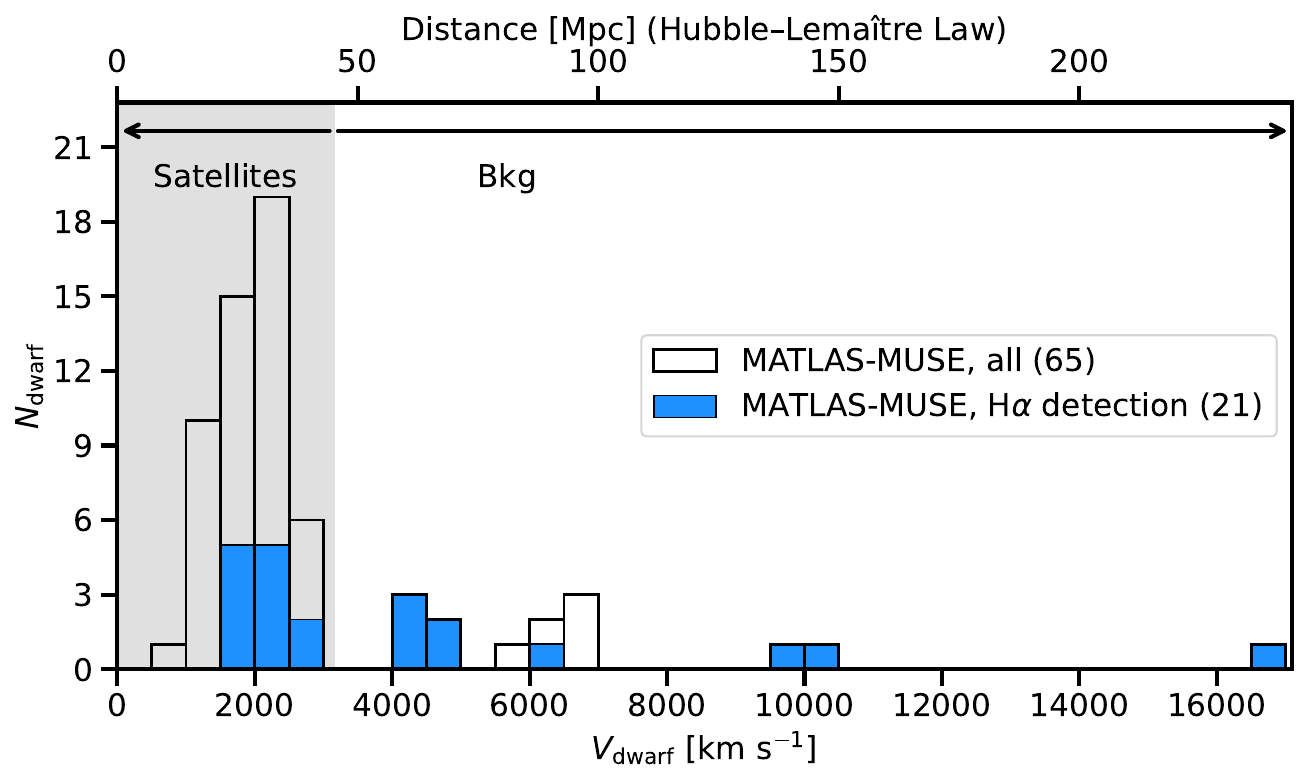}
    \caption{Distribution of the recessional velocities and corresponding distances, inferred via the Hubble–Lemaître law, for our full sample (black open bars) and the subsample with star formation (blue filled bars). The grey shaded region indicates the range of heliocentric velocities spanned by the ETGs in ATLAS$^\mathrm{3D}$. 14 of the 65 galaxies in the full sample are background dwarfs.}
    \label{fig:v_distribution}
\end{figure}

We measured stellar and gas recessional velocities independently for each galaxy, following the two-stage fitting procedure described in Secs.~\ref{subsubsec:ppxf_star} and ~\ref{subsubsec:ppxf_gas}: stellar velocities from the stellar continuum fit, and gas velocities, where emission lines are detected, from the gas-only fit. 
Both are taken as the median value across the spatial bins. 
We adopt the gas velocity as the recessional velocity when available, and the stellar velocity otherwise. 
Using this approach, we successfully measured recessional velocities for 65 of the 74 galaxies in the sample.
The remaining nine galaxies have insufficient S/N for reliable spectral fitting and no detectable emission lines.
These include four newly observed galaxies, MATLAS-6, 177, 262 and 1779, and five galaxies already flagged by \citet{heestersRadialVelocitiesStellar2023}, MATLAS-15, 205, 320, 321 and 1497.
Of the 65 galaxies with measured velocities, 21 show detected emission lines. 
Fig.~\ref {fig:v_distribution} shows the velocities of the full sample and the emission-line subset.
For the galaxies in common with \citet{heestersRadialVelocitiesStellar2023} and \citet{mullerDwarfGalaxiesMATLAS2025}, our results are consistent with a root-mean-square difference of 14 $\mathrm{km\,s^{-1}}$.

As described in Sec.~\ref{subsec:MATLAS}, the MATLAS dwarf catalogue was built from imaging alone, with each candidate identified within the field of a target ETG and consequently assumed to lie at that distance of the ETG, since the majority of dwarfs had no velocity information at the point of selection. 
A dwarf-like system that happens to lie along the same line of sight, but is physically unrelated and much farther away, is indistinguishable from a genuine MATLAS ETG satellite based on imaging alone. 
Our MUSE observations, by providing recessional velocities, allow us to directly test this assumption.

Applying the 10--45 Mpc distance range targeted by the MATLAS survey, we classify 51 of the 65 galaxies with measured velocities as MATLAS-MUSE satellites and the remaining 14 as MATLAS-MUSE background galaxies. 
This result suggests $\sim79\%$ of the MATLAS dwarf galaxies with MUSE-measured velocities are within the targeted volume, lower than the $\sim91\%$ estimate by \citet{habasNewlyDiscoveredDwarf2020} from 292 candidates with velocity measurements.
Notably, 9 of the 14 background galaxies exhibit strong emission lines, indicating ongoing star formation (Sec.~\ref{subsec:sfa}).
This is a natural consequence of how the MATLAS dwarf catalogue was built. Candidates were identified from imaging alone, with dwarfs seen near a massive ETG assumed to be its satellites. Quiescent dwarfs are rare in the field \citep{gehaSTELLARMASSTHRESHOLD2012}, so a candidate with early-type morphology is most likely a genuine satellite. Star-forming, irregular dwarfs, in contrast, look similar over a wide range of distances, and because the field dwarf population is dominated by star-forming systems, they make up most of the interlopers \citep[see also][]{heestersRadialVelocitiesStellar2023}.

\subsection{Host assignment}
\label{subsec:dwarf_host_dist_mass}

In the original MATLAS dwarf catalogue, each dwarf galaxy was assumed to be associated with the target ETG of the MATLAS field in which it was identified. \citet{habasNewlyDiscoveredDwarf2020} pointed out that this may be a poor assumption, especially in fields with multiple massive galaxies. 
To improve the distance estimates for our sample, we instead cross-matched the dwarfs with galaxies from the HECATE catalogue \citep{kovlakasHeraklionExtragalacticCatalogue2021}, which is estimated to be complete down to $L_\mathrm{B} \sim 10^{10}\,L_\mathrm{B,\odot}$, effectively encompassing the vast majority of massive galaxies within the volume occupied by our MATLAS-MUSE galaxies, including the background galaxies. 
For each galaxy, we identified the closest massive galaxy ($M_*\gtrsim10^{10}\,\mathrm{M_\odot}$) in phase-space as its host, and adopted the host stellar mass and distance from HECATE. 
Unlike \citet{heestersRadialVelocitiesStellar2023}, we used the HECATE catalogue rather than the ATLAS$^\mathrm{3D}$ parent sample of \citet{cappellariATLAS3DProjectVolumelimited2011}, since we wanted to extend this exercise to the MATLAS-MUSE background galaxies.

The distance of each dwarf is taken to be that of its assigned host.
For MATLAS-223, 1486 and 2209, no massive galaxy was identified within a projected separation of $\Delta R_\mathrm{proj} < 2$ Mpc and an absolute velocity difference of $|\Delta V_\mathrm{LOS}| < 500\,\mathrm{km\,s^{-1}}$. For these three galaxies, we instead estimated the distance from the recessional velocity using the Hubble–Lemaître law.

Using these revised distances, together with the apparent $g$-band magnitudes $m_\mathrm{g}$ and effective radii $R_\mathrm{eff}$ from \citet{poulainStructureMorphologyMATLAS2021}, we updated the absolute magnitudes $M_\mathrm{g}$ and physical $R_\mathrm{eff}$ in kpc. The resulting distribution of our sample in the size–luminosity ($R_\mathrm{eff}$–$M_\mathrm{g}$) plane is shown in Fig.~\ref{fig:reff_vs_mag}, where we compare our galaxies with the full MATLAS dwarf catalogue \citep[see also][]{habasNewlyDiscoveredDwarf2020,poulainStructureMorphologyMATLAS2021,poulainHIObservationsMATLAS2022,marleauUltraDiffuseGalaxies2021,heestersRadialVelocitiesStellar2023}. 
Since velocity and distance measurements are unavailable for most MATLAS dwarfs, their physical $R_\mathrm{eff}$ and $M_\mathrm{g}$ are instead estimated by adopting the distance of the central ETG in the field where each dwarf is located. 
Despite the sample being assembled from 12 proposals with different scientific goals, the MATLAS-MUSE satellites remain representative of the whole MATLAS population except the smallest, lowest-luminosity galaxies.

We also recomputed the stellar masses reported by \citet{habasNewlyDiscoveredDwarf2020} with our updated distances. 
Those masses were derived from the empirical colour--stellar-mass relation of \citet{taylorGalaxyMassAssembly2011}, which relates the stellar mass to the $(g-i)$ colour and the rest-frame $i$-band absolute magnitude.
\citet{habasNewlyDiscoveredDwarf2020} assumed that each dwarf lies at the distance of the central ETG in its field, so we rescaled their values to the updated distances. 
The MATLAS-MUSE satellite galaxies have a median stellar mass of $\log_{10}(M_*/{\rm M}_\odot) = 7.51$ and a range of $6.66$ to $9.11$.
In comparison, the background galaxies are systematically more massive than the satellites, with a median of $\log_{10}(M_*/{\rm M}_\odot) = 8.27$ and a range of $7.88$ to $9.47$. 
They nonetheless remain broadly within the dwarf regime.

\subsection{Ionising mechanisms}
\label{subsec:ionising_mechanisms}

\begin{figure}
    \centering
    \includegraphics[width=\columnwidth]{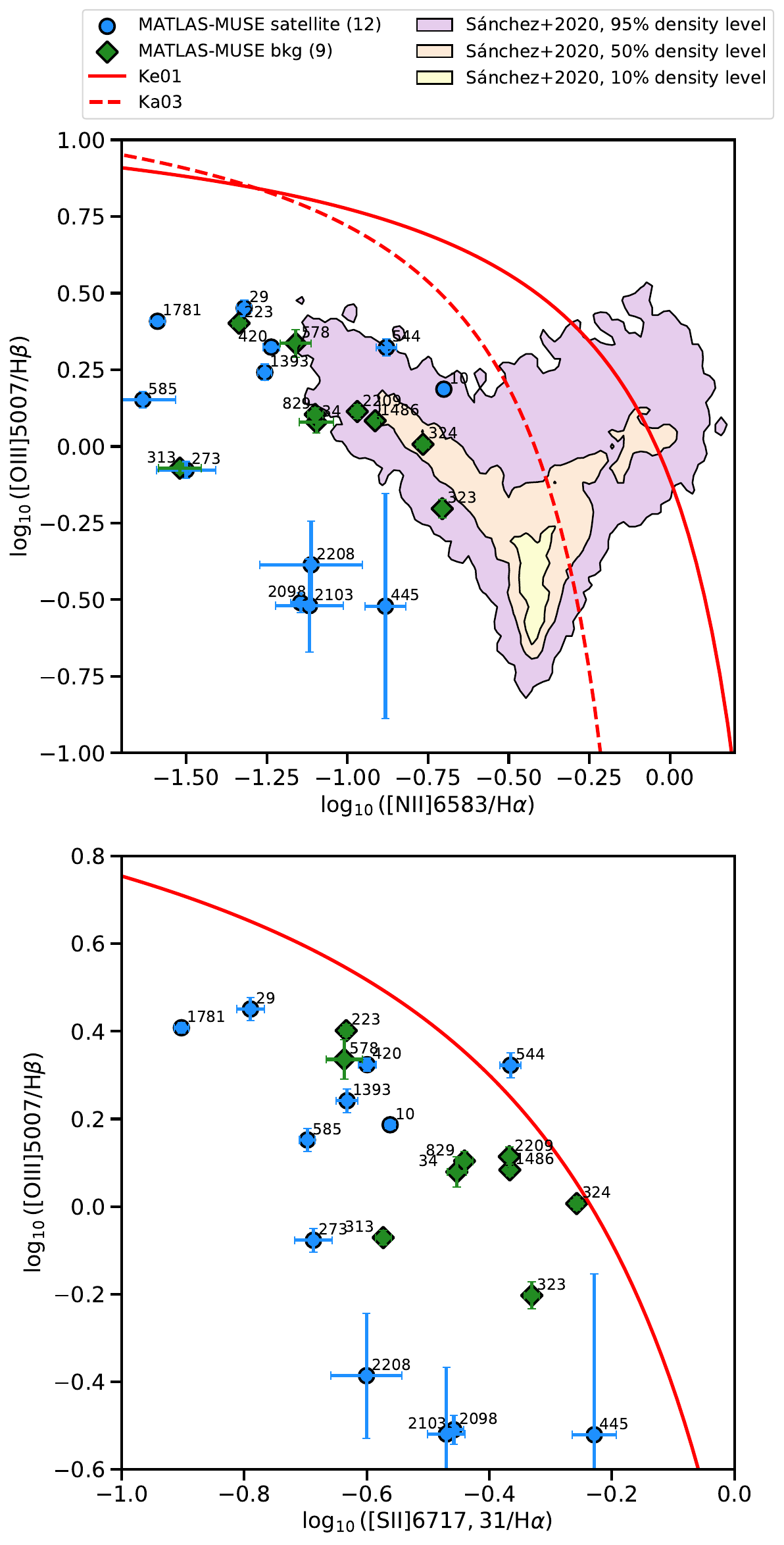}
    \caption{The {[NII]} (top) and {[SII]} (bottom) BPT diagrams for our dwarf galaxies with detected emission lines. Blue circles correspond to MATLAS-MUSE satellites and green diamonds to MATLAS-MUSE background galaxies; error bars represent the 1$\sigma$ uncertainty. The theoretical maximum starburst demarcation line of \citet{kewleyTheoreticalModelingStarburst2001} and the more conservative demarcation line of \citet{kauffmannHostGalaxiesActive2003} are plotted as the red solid and dashed lines, respectively. Galaxies lying above the Ka03 line in {[NII]} plot and Ke01 line in {[SII]} plot are inconsistent with pure star-formation ionisation; they are considered AGN or composite candidates. We compare our results with the general galaxy population from other IFS studies compiled by \citet{sanchezSpatiallyResolvedSpectroscopic2020}, shown as coloured contours at the 10\%, 50\%, and 95\% levels of the galaxy distribution. Each galaxy is labelled with the MATLAS IDs.}
    \label{fig:bpt}
\end{figure}

Out of the 65 dwarfs, 21 show clear emission lines, with nine of them classified as background galaxies.
The different excitation and ionisation mechanisms in gas can be disentangled by studying the ratios between different emission lines.
We derived the line fluxes from the integrated gas spectra extracted from the combined gas bin and employed the Baldwin–Phillips–Terlevich \citep[BPT;][]{baldwinClassificationParametersEmissionline1981} diagnostic diagrams.
We show the diagnostic diagrams of [OIII]5007/H$\beta$ vs [NII]6583/H$\alpha$ (top) and [SII]6717+6731/H$\alpha$ (bottom) in Fig.~\ref{fig:bpt}.
We overlay the theoretical maximum starburst demarcation line of \citet[][hereafter Ke01]{kewleyTheoreticalModelingStarburst2001}.
We also overlay the more conservative demarcation line of \citet[][hereafter Ka03]{kauffmannHostGalaxiesActive2003}, which describes the beginning of the composite region where a substantial number of active galactic nuclei coexist with strongly star-forming galaxies.
Because each point in Fig.~\ref{fig:bpt} is derived from the integrated gas spectrum of the combined gas bin, it combines emission from many distinct star-forming regions across each galaxy.
Therefore, this diagnostic reflects the dominant ionisation source integrated over the whole galaxy, rather than any localised contribution.
Several of our galaxies lie outside the distribution compiled by \citet{sanchezSpatiallyResolvedSpectroscopic2020}, which is drawn from IFS surveys of predominantly massive systems and includes comparatively few dwarfs. 
The low-metallicity regime our galaxies occupy is therefore only sparsely sampled, and scatter beyond the contours is expected.
The bulk of our emission-line galaxies fall well within the star-forming region in both diagrams, indicating that photoionisation by young massive stars dominates on this global scale; we adopt this as our working assumption throughout the paper.
In fact, this is consistent with our observation that the ionised gas is often offset from the stellar body, a configuration that is difficult to explain through an active galactic nucleus (AGN) contribution alone.
We note, however, that this does not preclude the presence of a spatially localised, hidden AGN in individual systems: a dedicated analysis using spatially resolved BPT diagrams to search for such contributions is presented in a forthcoming companion study (F\"ugenschuh et al., in prep.).

\subsection{Star formation activities}
\label{subsec:sfa}

We determined the star formation rates (SFRs) from the H$\alpha$ flux measured in the integrated gas spectrum extracted from the combined gas bin, using the calibration of \citet{kennicuttStarFormationMilky2012}, assuming a \citet{kroupaVariationInitialMass2001} initial mass function (IMF). 
As a consistency check, we also computed total H$\alpha$ fluxes by summing the flux from all individual bins.
We found consistent results with a fractional root-mean-square difference of 4\%. 
For galaxies without detected emission lines, we estimated upper limits on the SFRs using the $3\sigma$ detection limit of the H$\alpha$ line.

\begin{figure}
	\includegraphics[width=\columnwidth]{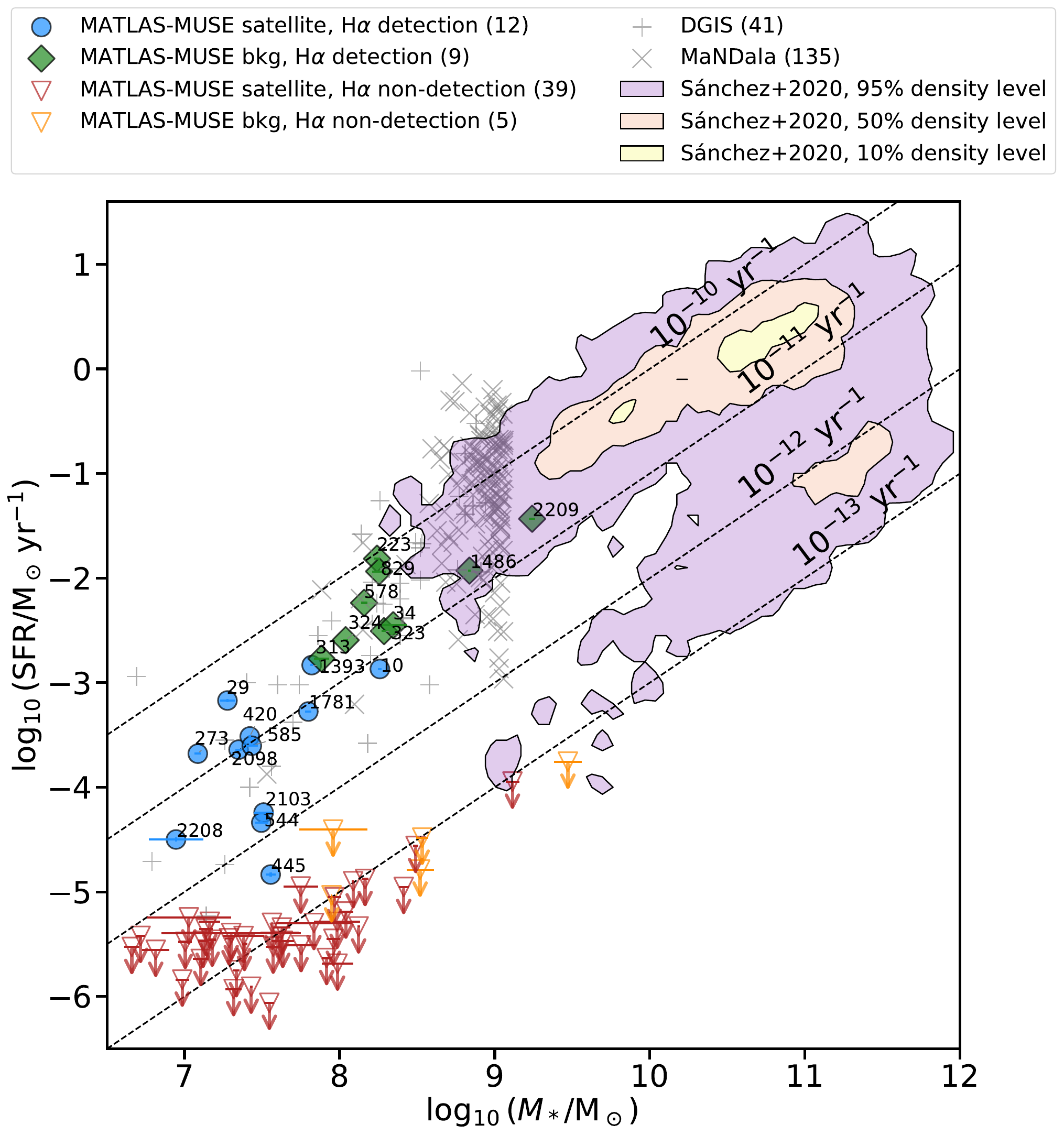}
    \caption{Star formation rate (SFR) versus stellar mass. 
    The SFRs derived from the H$\alpha$ flux of galaxies with emission lines are shown as blue circles and green diamonds, representing satellite and background galaxies, respectively. 
    For galaxies without detectable emission lines, the upper limits of the SFR inferred from the continuum are shown as red and orange arrows, corresponding to satellite and background galaxies, respectively. 
    Error bars represent the 1$\sigma$ uncertainty.
    The uncertainties in SFR for emission-line galaxies are smaller than the symbol size. 
    The grey dashed lines indicate the sSFR of $10^{-10}, 10^{-11}, 10^{-12}$ and $10^{-13} \,\mathrm{yr^{-1}}$.
    Shown is a comparison of our results with data from other IFS studies: the general galaxy population \citep[coloured contours indicating 10\%, 50\%, and 95\% level;][]{sanchezSpatiallyResolvedSpectroscopic2020}, dwarf galaxies from DGIS \citep[grey plus;][]{liDwarfGalaxyIntegralfield2026} and MaNDala \citep[grey cross;][]{cano-diazSDSSIVMaNGAMaNGA2022}. 
    Each emission-line galaxy is labelled with the MATLAS IDs.}
    \label{fig:sfr_vs_mass}
\end{figure}

Following other studies \citep[e.g.][]{gehaSAGASurveyIV2024,morganDeepGalaxyStellar2025}, we define galaxies with specific star-formation rate $\mathrm{sSFR} < 10^{-11}\,\mathrm{yr^{-1}}$ as quiescent.
We adopt this threshold for consistency with the literature, though the choice of cut is somewhat arbitrary.
Under this definition, a number of galaxies with substantial star-forming gas reservoirs (MATLAS-10, 1781 and 2098) are classified as quiescent. 
Similarly, all galaxies without H$\alpha$ detection have an upper limit on their sSFR of $\log_{10}(\mathrm{sSFR/yr^{-1}}) < -12$, so we safely consider them quiescent. 
The numbers of emission-line galaxies and star-forming galaxies are summarised in Table~\ref{tab:sf_gal_count}, and the resulting SFRs and upper limits are shown as a function of stellar mass in Fig.~\ref{fig:sfr_vs_mass}.

The majority of our star-forming galaxies fall in the range $-11 \lesssim \log_{10}(\mathrm{sSFR/yr^{-1}}) < -10$, forming an almost seamless continuation of the star-forming main sequence defined by the literature compilation of \citet{sanchezSpatiallyResolvedSpectroscopic2020}.
Notably, no MATLAS system, whether satellite or background, exceeds $\log_{10}(\mathrm{sSFR/yr^{-1}}) = -10$, indicating there are no starbursts in our sample. 
A separate population of four galaxies, MATLAS-445, 544, 2103 and 2208, is instead detected at $\log_{10}(\mathrm{sSFR/yr^{-1}}) < -11.4$.
We interpret these systems as being in the process of fully quenching, and they are formally classified as quiescent under the sSFR threshold adopted above. 
We show the spectra of these low-sSFR galaxies extracted from the combined gas bin in Fig.~\ref{fig:poor_hbeta_spec}.

\begin{table}
\centering
\caption{Classification of MATLAS-MUSE satellite and background galaxies by H$\alpha$ detection and star-formation activity. Galaxies with $\mathrm{sSFR} < 10^{-11}\,\mathrm{yr^{-1}}$ are defined as quiescent galaxies.}
\label{tab:sf_gal_count}
\resizebox{\columnwidth}{!}{%
\begin{tabular}{@{}lcc@{}}
\toprule
 & \shortstack{MATLAS-MUSE\\satellite galaxies} & \shortstack{MATLAS-MUSE\\background galaxies} \\ \midrule
H$\alpha$ non-detection (\textless{} 3$\sigma$) & 39 & 5 \\
H$\alpha$ detection (\textgreater{} 3$\sigma$) and quiescent & 7 & 0 \\
H$\alpha$ detection (\textgreater{} 3$\sigma$) and star-forming & 5 & 9 \\ \midrule
Subtotal & 51 & 14 \\ \bottomrule
\end{tabular}%
}
\end{table}

\subsection{Gas-phase metallicity}
\label{subsec:metal}

We estimated the gas-phase metallicity and chemical abundances of the star-forming regions using the empirically calibrated strong-line methods presented by \citet{marinoO3N2N2Abundance2013}. 

The oxygen abundance based on the N2 index is given by
\begin{equation}
12 + \log_{10}(\mathrm{O/H}) = (8.743 \pm 0.027) + (0.462 \pm 0.024)\times \mathrm{N2},
\end{equation}
where 
\begin{equation}
\mathrm{N} 2=\log_{10} \left(\frac{\mathrm{I}([\mathrm{NII}] 6583)}{\mathrm{I}(\mathrm{H} \alpha)}\right) ,    
\end{equation}
and the calibration is valid for $-1.6 < \mathrm{N2} < -0.2$, with 68\%
of the calibrating measurements lying within $\pm0.16$ dex of the fit.

Similarly, the O3N2-based calibration is
\begin{equation}
    12+\log_{10} (\mathrm{O} / \mathrm{H})=(8.533 \pm 0.012)-(0.214 \pm 0.012) \times \mathrm{O3N2} ,
\end{equation}
where 
\begin{equation}
    \mathrm{O} 3 \mathrm{N} 2=\log_{10} \left(\frac{\mathrm{I}([\mathrm{OIII}] 5007)}{\mathrm{I}(\mathrm{H} \beta)}   \frac{\mathrm{I}(\mathrm{H} \alpha)}{\mathrm{I}([\mathrm{NII}] 6583)}\right) ,
\end{equation}
valid for $-1.1 < \mathrm{O3N2} < 1.7$, with a corresponding 68\%
scatter of $\pm0.18$ dex.

Galaxies with insufficient signal-to-noise ratios ($S/N < 3$) in the required diagnostic lines, or those with indices falling outside the formal validity ranges, are excluded from the abundance analysis. 
The two criteria affect different galaxies.

Six galaxies (MATLAS-273, 313, 445, 585, 2103 and 2208) are excluded due to low S/N in {[NII]} and/or H$\beta$.
Three of them (MATLAS-445, 2103 and 2208) belong to the low-sSFR population identified in Sec.~\ref{subsec:sfa}. 
They are excluded from both calibrations.

Three galaxies (MATLAS-29, 223 and 1781) have sufficient signal but
lie above the upper bound of the O3N2 range. All three yield valid N2
abundances, and these are the three lowest in our sample
($12+\log_{10}(\mathrm{O/H}) = 8.14$, 8.12 and 8.01), consistent with the
upper O3N2 limit corresponding to $12+\log_{10}(\mathrm{O/H}) \approx 8.17$ on
the same calibration. 
\citet{marinoO3N2N2Abundance2013} attributed this limit
to the large dispersion of their $T_{\rm e}$-based calibrating data at low
metallicity.

\begin{figure*}
    \centering
    \includegraphics[width=\textwidth]{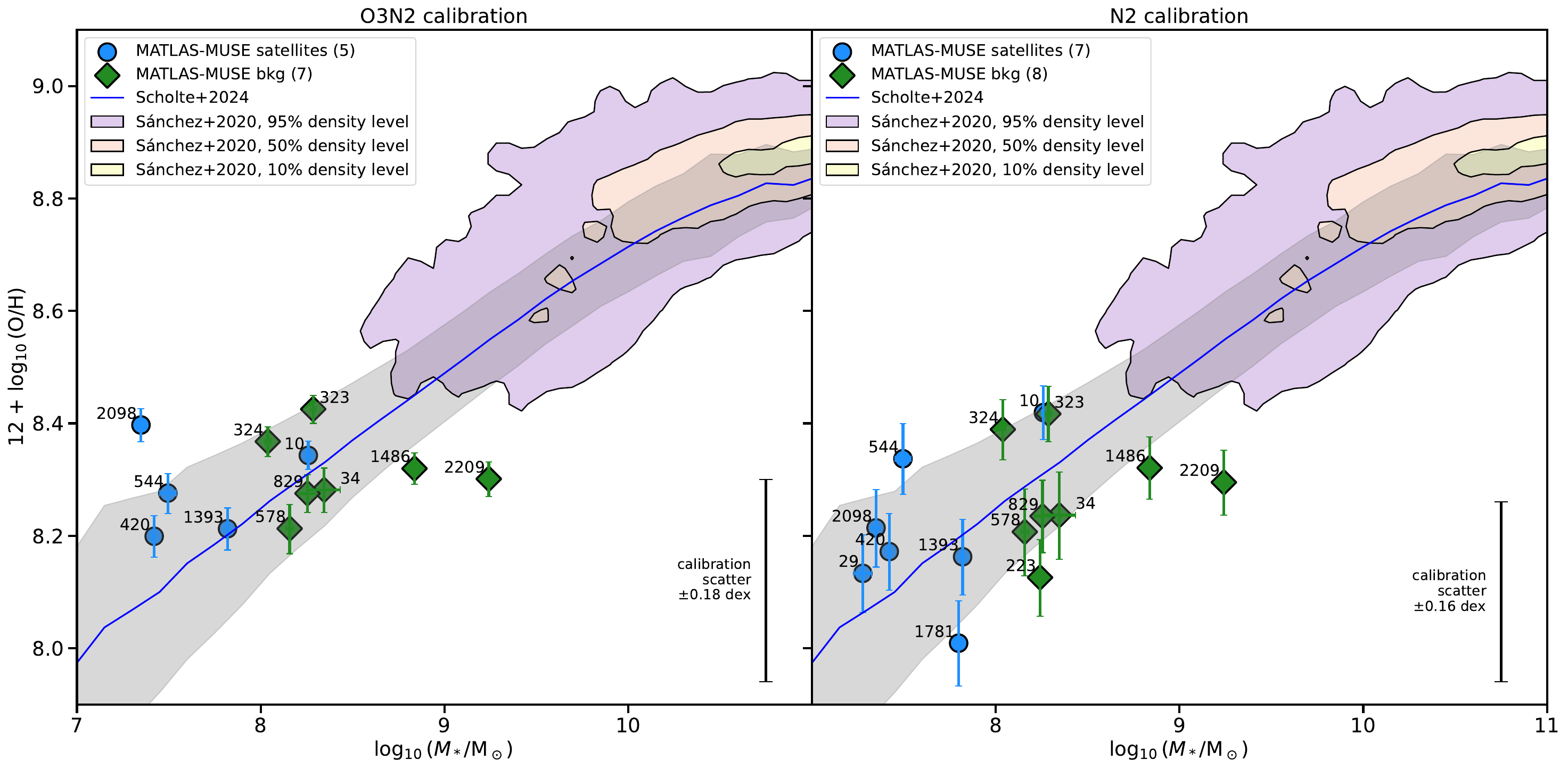}
    \caption{Gas-phase metallicity as a function of stellar mass for the emission-line galaxies in our sample.
    Metallicities are calculated using the O3N2 (left) and N2 (right) calibrations derived by \citet{marinoO3N2N2Abundance2013}.
    The bar in the lower right of each panel shows the 68\% scatter of the corresponding calibration.
    MATLAS-MUSE satellites are denoted by blue circles, while the background galaxies are shown as green diamonds.
    Error bars represent the errors in metallicity propagated from the uncertainties in line fluxes.
    Only galaxies with sufficient S/N for the required diagnostic lines and those with valid N2 and O3N2 are included in the figure. 
    Each galaxy is labelled with the MATLAS IDs.
    For comparison, we overlay data compiled by \citet{sanchezSpatiallyResolvedSpectroscopic2020}, with coloured contours indicating the 10, 50, and 95\% density levels.
    The solid blue line and surrounding grey shaded region represent the mass-metallicity relation derived by \citet{scholteAtomicGasSequence2024} from their emission-line flux-limited sample, with the shading indicating the associated standard deviation. 
    The data used in this figure are presented in Table~\ref{tab:metal}.}
    \label{fig:z_vs_mass}
\end{figure*}

In total, 12 galaxies (five MATLAS-MUSE satellites and seven background
galaxies) meet the criteria for the O3N2 calculation, while 15 (seven
satellites and eight background galaxies) are used for N2.
The results are shown in Fig.~\ref{fig:z_vs_mass}. 
Table~\ref{tab:metal} lists the individual gas-phase metallicities, together with the stellar metallicities and ages from \citet{heestersRadialVelocitiesStellar2023} and \citet{mullerDwarfGalaxiesMATLAS2025}.

As shown in Fig.~\ref{fig:z_vs_mass}, our sample follows the mass–metallicity relation reported by \citet{scholteAtomicGasSequence2024} for galaxies in the $10^{6.5}$ to $10^{11.5}\,{\rm M}_\odot$ range, with the exception of MATLAS-1486 and 2209.
The main result is the absence of extreme outliers: none of our galaxies is either strongly metal-poor or metal-rich.
This is consistent with our finding in Sec.~\ref{subsec:sfa} that these same galaxies also follow the star-forming main sequence.




\section{Spatially resolved properties of the star-forming gas}
\label{sec:result_spatial}

Spatially resolved properties reveal structural and kinematic information that integrated quantities alone cannot capture and are essential for identifying the imprints left by the different physical processes \citep[e.g.][]{poggiantiGASPGasStripping2017,poggiantiMUSEViewRam2025,vulcaniGASPXXXIIIAbility2021}, such as ram-pressure stripping, tidal interactions, starvation, and mergers, which regulate star formation and quenching in dwarf galaxies. 
Examples of the H$\alpha$ intensity maps and velocity fields are shown in Fig.~\ref{fig:cutout}. 
The remaining maps are presented in Appendix~\ref{appendix:cutout}. 

\begin{figure*}
    \centering
    \includegraphics[width=1\textwidth]{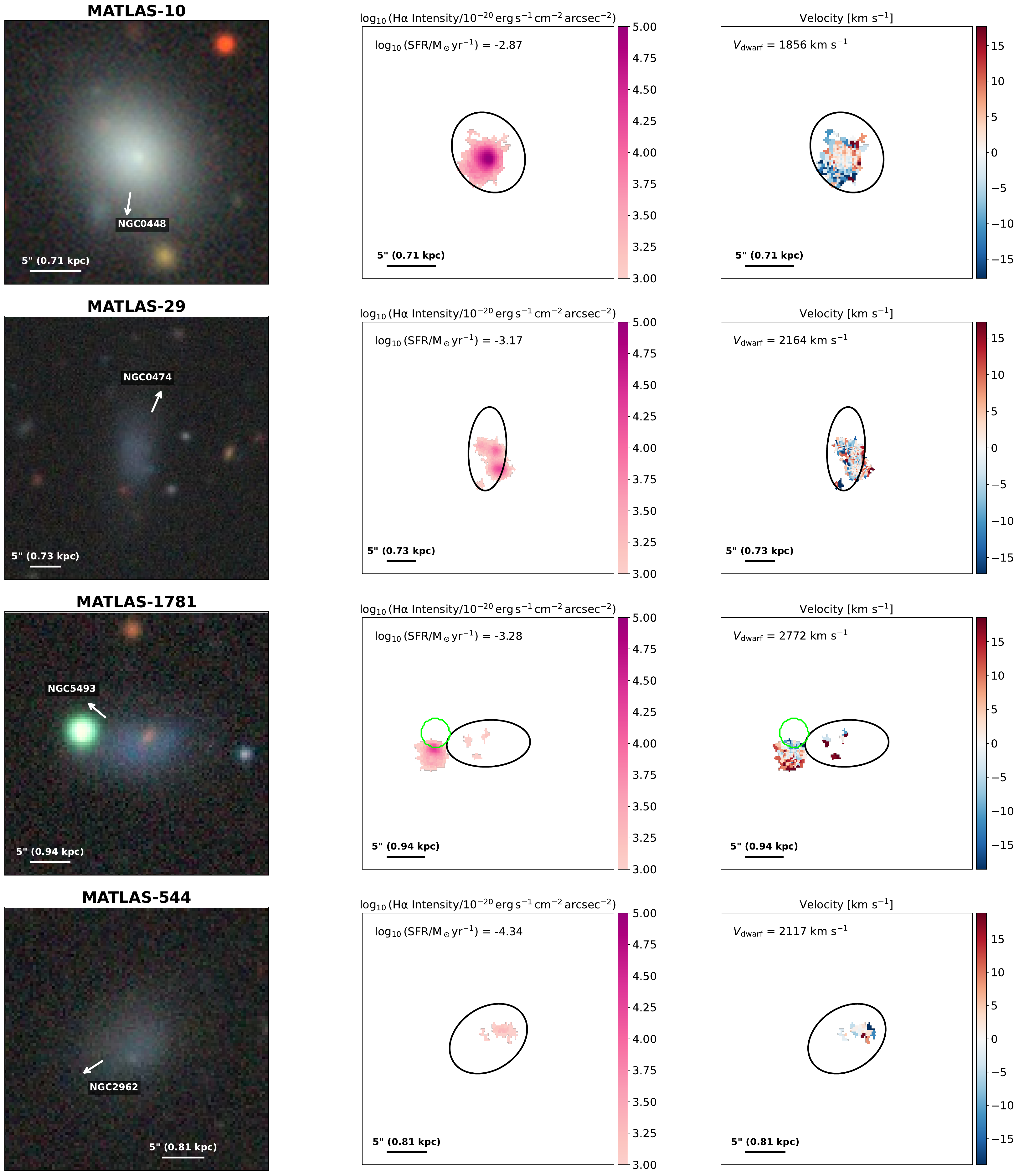}
    \caption{Examples of H$\alpha$ intensity and velocity maps for galaxies with detected H$\alpha$ emission.
    Left column: optical images from the DESI Legacy Imaging Surveys \citep{deyOverviewDESILegacy2019}. The white arrow indicates the direction towards the closest massive galaxy (Sec.~\ref{subsec:dwarf_host_dist_mass}).
    Middle column: the H$\alpha$ intensity map. For all galaxies, the H$\alpha$ intensity colour scale is fixed to $3 < \log_{10}\left(I(\mathrm{H\alpha})\,/\,\mathrm{10^{-20}\,erg\,s^{-1}\,cm^{-2}\,arcsec^{-2}}\right) < 5$.
    Right column: the velocity map, shown relative to the systemic velocity of each galaxy. The photometric extent of each galaxy is indicated by the black solid ellipse, with geometric parameters $R_\mathrm{eff}$, $b/a$, and position angle from \citet{poulainStructureMorphologyMATLAS2021}. The velocity colour scale is symmetric about zero, so that white corresponds to the systemic velocity; its extent is set by the larger of the 5th and 95th percentiles of the velocity map in absolute value, floored at $\pm10\,\mathrm{km\,s^{-1}}$ so that galaxies with a near-flat velocity field are not shown on an overly narrow scale.
    The measured SFR and the recessional velocity of each galaxy are indicated in the middle and right panels, respectively.
    The horizontal bar denotes a scale of 5$^{\prime\prime}$, with the corresponding physical scale given in kpc.
    The cutout width is six times $R_\mathrm{eff}$.
    For MATLAS-1781, a green circle marks the position of the foreground star in the H$\alpha$ intensity and velocity maps.}
    \label{fig:cutout}
\end{figure*}

\subsection{Morphology of the star-forming gas in emission-line galaxies}
\label{subsec:sf_gas_morph}

\begin{figure}
    \includegraphics[width=\columnwidth]{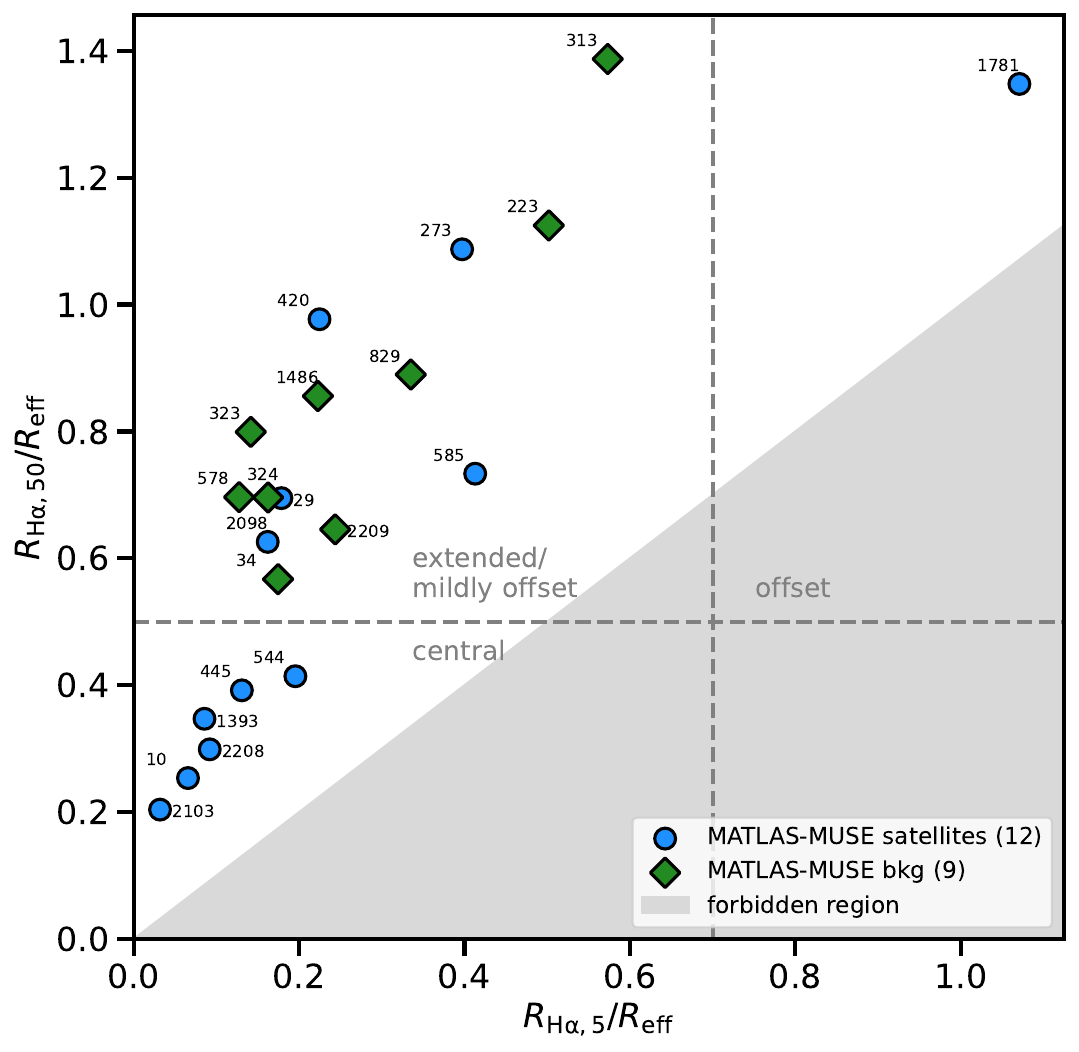}
    \caption{$R_\mathrm{H\alpha,50}$ vs $R_\mathrm{H\alpha,5}$ of the H$\alpha$ emission, both normalised by $R_\mathrm{eff}$, for the MATLAS-MUSE satellites (blue circles) and background galaxies (green diamonds). 
    The dashed line indicates the empirical boundary separating the three morphological categories defined in Sec.~\ref{subsec:sf_gas_morph}: central, extended/mildly offset and offset.
    The shaded region indicates the forbidden region where $R_\mathrm{H\alpha,50} < R_\mathrm{H\alpha,5}$.
    Each galaxy is labelled with the MATLAS IDs.}
    \label{fig:Rx_vs_Rx}
\end{figure}

Our emission-line dwarf galaxies exhibit a diverse range of ionised gas morphologies, as illustrated in Fig.~\ref{fig:cutout} and the figures in Appendix~\ref{appendix:cutout}.
To quantify how concentrated the star-forming gas is, we define $R_\mathrm{H\alpha,X}$ as the semi-major axis of the elliptical aperture enclosing $X = 5$, $50$, and $90\%$ of the total H$\alpha$ flux, the H$\alpha$ equivalent of a half-light radius.
The aperture geometry, $R_\mathrm{eff}$, $b/a$, and position angle, follows \citet{poulainStructureMorphologyMATLAS2021}. 
Normalising each $R_\mathrm{H\alpha,X}$ by $R_\mathrm{eff}$ then allows us to directly compare the extent of the star-forming gas to that of the stellar body.
The smaller this ratio, the more concentrated the star formation relative to the stellar light.
The values of $R_\mathrm{H\alpha,5}$, $R_\mathrm{H\alpha,50}$, and $R_\mathrm{H\alpha,90}$ for each emission-line galaxy are tabulated in Table~\ref{tab:Halpha_Rx}.
Fig.~\ref{fig:Rx_vs_Rx} shows $R_\mathrm{H\alpha,50}$ versus $R_\mathrm{H\alpha,5}$, normalised by $R_\mathrm{eff}$, for all emission-line galaxies.
Based on their distribution in this plane, assisted by visual inspection of the H$\alpha$ maps, we can roughly separate the sample into three morphological categories.
\newline

\textit{Central} (bottom left). These galaxies retain the majority of their star-forming gas around their photometric centres. This group includes all four low-sSFR galaxies and two of the most massive MATLAS-MUSE emission-line satellites, MATLAS-10 and MATLAS-1393.
\newline

\textit{Extended/Mildly offset} (top left). All background galaxies fall into this group due to their extended, spatially scattered H$\alpha$ emission, which gives large $R_\mathrm{H\alpha,50}$ and small $R_\mathrm{H\alpha,5}$. A subset of MATLAS-MUSE satellites also occupies this region, though for a different reason: their primary star-forming regions are mildly displaced from the photometric centre, likewise producing large $R_\mathrm{H\alpha,50}$, yet a substantial fraction of the emission still remains within $R_\mathrm{eff}$, keeping $R_\mathrm{H\alpha,5}$ small.
\newline

\textit{Offset} (top right). This group contains a single galaxy, MATLAS-1781, whose star-forming gas is significantly displaced from the photometric centre, making it unique within our sample.
\newline

Notably, all background galaxies are classified as extended/mildly offset, exhibiting more extended, irregular, and fragmented H$\alpha$ morphologies than the confirmed satellites, which are distributed more evenly between the central and extended/mildly offset categories. 
We note, however, that the apparent fragmentation of the H$\alpha$ emission may partly be an artefact of sensitivity limitations, whereby faint inter-clump emission falls below the 3$\sigma$ detection threshold, and regions that are intrinsically connected appear as discrete structures.

The presence of extended and offset star formation in our sample has important implications for single-aperture spectroscopic surveys, such as the earlier phases of SDSS \citep{yorkSloanDigitalSky2000} and Satellites Around Galactic Analogs survey \citep[SAGA;][]{gehaSAGASurveySatellite2017}, where the fibre or slit is centrally aligned with the brightest region of the galaxy. 
This is particularly problematic for nearby galaxies, as their sizes are larger than the fibre diameter projected on the sky, leading to biased measurements of global properties \citep[e.g.][]{baldry2dFGalaxyRedshift2002, perez-gonzalezSpatialAnalysisHa2003}. While such surveys routinely apply aperture corrections \citep[e.g.][]{bauerGalaxyMassAssembly2013,gehaSAGASurveyIV2024}, these corrections often implicitly assume that the emission within the central aperture is representative of the entire galaxy and that the underlying star-forming properties are spatially homogeneous \citep{hopkinsStarFormationRate2003}. 
Alternative approaches that employ empirically derived corrections \citep{brinchmannPhysicalPropertiesStarforming2004} only capture the average behaviour of the population, and so fail to capture localised, irregular, or offset emission such as that seen in our sample.
By providing complete two-dimensional spatial coverage for each target, our IFS observations avoid these aperture-related biases.

MATLAS-1781 provides a striking illustration of this point. 
Its primary star-forming region lies entirely outside $R_\mathrm{eff}$ and would be missed by a centrally placed aperture.
This star-forming region also spatially overlaps with a bright foreground star, such that the spectrum in many affected spaxels blends starlight with the underlying ionised gas emission, introducing significant uncertainties in photometric analyses.
The spectroscopic nature of our IFS data allows us to decouple the ionised gas emission from this contamination, enabling a reliable characterisation of the underlying star-forming region.


\subsection{Kinematics of star-forming gas}
\label{subsec:sf_gas_kin}

All background galaxies exhibit a clear gradient in their ionised gas velocity map (Fig.~\ref{fig:cutout_bkg}), despite the fragmented spatial distribution of their H$\alpha$ emission. 
Such a gradient is consistent with the existence of ordered rotation in their ionised gas. 
MATLAS-223 is a particularly notable example, displaying a well-ordered velocity field with an optical morphology showing hints of spiral arms.

In contrast, our MATLAS-MUSE satellites show weaker velocity gradients, with amplitude considerably smaller than that of the background population.
We attempted to assess the significance of this rotation via the ratio of rotation velocity to velocity dispersion. 
As a first check, we computed the flux-weighted gas velocity dispersion from our dispersion maps and obtained $\sim10$--$30\,\mathrm{km\,s^{-1}}$.
However, this value lies below MUSE instrumental line broadening ($\sigma_\mathrm{LSF}\sim50\,\mathrm{km\,s^{-1}}$), meaning our velocity dispersion measurements are biased.
We therefore conclude that this comparison cannot be used to determine whether our galaxies are rotationally or pressure supported.

Nonetheless, the weaker velocity gradient of the MATLAS-MUSE satellites is consistent with the trend of galaxies becoming less disc-like and less rotationally supported with decreasing stellar mass \citep{sanchez-janssenThinDiscsThick2010}, given that the confirmed satellites are systematically less massive than the background galaxies.

This brings us back to the morphological difference reported in Sec.~\ref{subsec:sf_gas_morph}.
As Table~\ref{tab:everything} shows, the two samples differ in stellar mass and distance as well as in environment, and these quantities are coupled by our selection of background galaxies. A comparison sample matched in stellar mass and distance will therefore be required before either difference can be attributed to environment.



\subsection{Possible origins of the observed gas morphologies}

Stellar ages are available for a subset of our sample from \citet{heestersRadialVelocitiesStellar2023} and \citet{mullerDwarfGalaxiesMATLAS2025}, and all of them are old, with a median of 9.3 Gyr. 
Therefore, the recent star formation we detect takes place on top of an old stellar population rather than in a newly formed system. 
Whether it represents the continuation of a smooth star formation activity sustained since early times or a reignition following an earlier quiescent phase cannot be distinguished without a temporally resolved star formation history, which would also be required to test for starvation.
Such an analysis is not feasible with the present data, in which the stellar continuum has low S/N and its absorption features are not prominent enough.
\citet{heestersRadialVelocitiesStellar2023} reported the same limitation, and attributed the large uncertainties in their age estimates to it.

The centrally concentrated systems are consistent with outside-in quenching \citep{koopmannHaMorphologiesEnvironmental2004}. 
Outside-in quenching is often seen as a signature of environmentally driven
mechanisms, including tidal interactions and ram pressure stripping, which preferentially remove or heat gas in the outer regions.
MATLAS-10 and 1393 both show radially declining H$\alpha$ surface brightness, and our low-sSFR galaxies retain only traces of star-forming gas confined to their central regions.
This is consistent with them undergoing outside-in gas removal, since gas at the bottom of the potential well is the most tightly bound and therefore the last to be lost.

Star formation in a number of our dwarfs is offset from their photometric centres.
Offset star formation is not uncommon among dwarfs \citep[e.g.][]{elmegreenLocalTadpoleGalaxies2012,sanchezalmeidaLocalizedStarburstsDwarf2015,luoSpatiallyResolvedStar2026}.
Low-mass systems have shallow potential wells and are more susceptible to stochastic processes \citep{mateoDwarfGalaxiesLocal1998}, which can displace star formation from the stellar centre.
A merger with another low-mass system offers a possible explanation \citep{lelliTriggeringStarburstsLowmass2014}, but the MATLAS images show no disturbance in the stellar continuum and no secondary continuum peak underlying the star-forming gas, so we consider this unlikely. 
In the tadpole galaxies of \citet{elmegreenLocalTadpoleGalaxies2012}, external gas supply is identified by the low gaseous metallicity, whereas our galaxies mostly follow the mass-metallicity relation.
However, this does not rule out an external origin, since the nearby massive galaxies could process the gas around our dwarfs. 
Hence, the metallicity of the star-forming region could be diluted far less than by the supply of near-pristine gas.
Distinguishing between the remaining possibilities will require a spatially resolved star formation history and a higher continuum S/N than our data provide.

\section{MATLAS environment}
\label{sec:env}

Having characterised the integrated and spatially resolved properties of the ionised gas, we now examine their dependence on the environment.
Dwarf galaxies are especially susceptible to environmental influences owing to their shallow gravitational potential wells: satellites in more massive haloes are expected to experience stronger tidal effects and more efficient ram-pressure stripping from a denser intragroup medium or the circumgalactic medium, with more frequent gravitational encounters further enhancing environmentally driven perturbations.
As described in Sec.~\ref{subsec:MATLAS}, the MATLAS survey images wide fields centred on the MATLAS ETGs \citep{cappellariATLAS3DProjectVolumelimited2011} in low- to moderate-density environments.

We have shown in Fig.~\ref{fig:reff_vs_mag} that our MATLAS-MUSE satellites are broadly representative of the MATLAS dwarf population, except for its faintest and smallest members, and therefore sample the typical dwarfs of this environment (see Sec.~\ref{subsec:quenched_fraction} for a caveat on their morphological mix). Since the background galaxies are biased towards the brighter, star-forming systems, we restrict the environmental analysis to the 51 satellites.
We first present the quenched fraction and compare it with dwarfs in the literature (Sec.~\ref{subsec:quenched_fraction}). Using the host assignments of Sec.~\ref{subsec:host}, we then test whether quenching depends on host stellar mass, on position in projected phase space, or on the local surface density of massive neighbours (Sec.~\ref{subsec:host}).

\subsection{Quenched fraction}
\label{subsec:quenched_fraction}

Of the 51 confirmed MATLAS-MUSE satellites, 5 are classified as star-forming using the $\mathrm{sSFR} > 10^{-11}\,\mathrm{yr^{-1}}$ threshold defined in Sec.~\ref{subsec:sfa}. 
Although this cut is somewhat arbitrary, we adopt it for consistency with the literature. 
This yields an overall quenched fraction of $\sim90\%$. 
We divide the MATLAS-MUSE satellites into five stellar-mass bins, so each bin contains $\sim 10$ galaxies, and then compute the quenched fraction in each bin.

\begin{figure}
    \centering
    \includegraphics[width=\columnwidth]{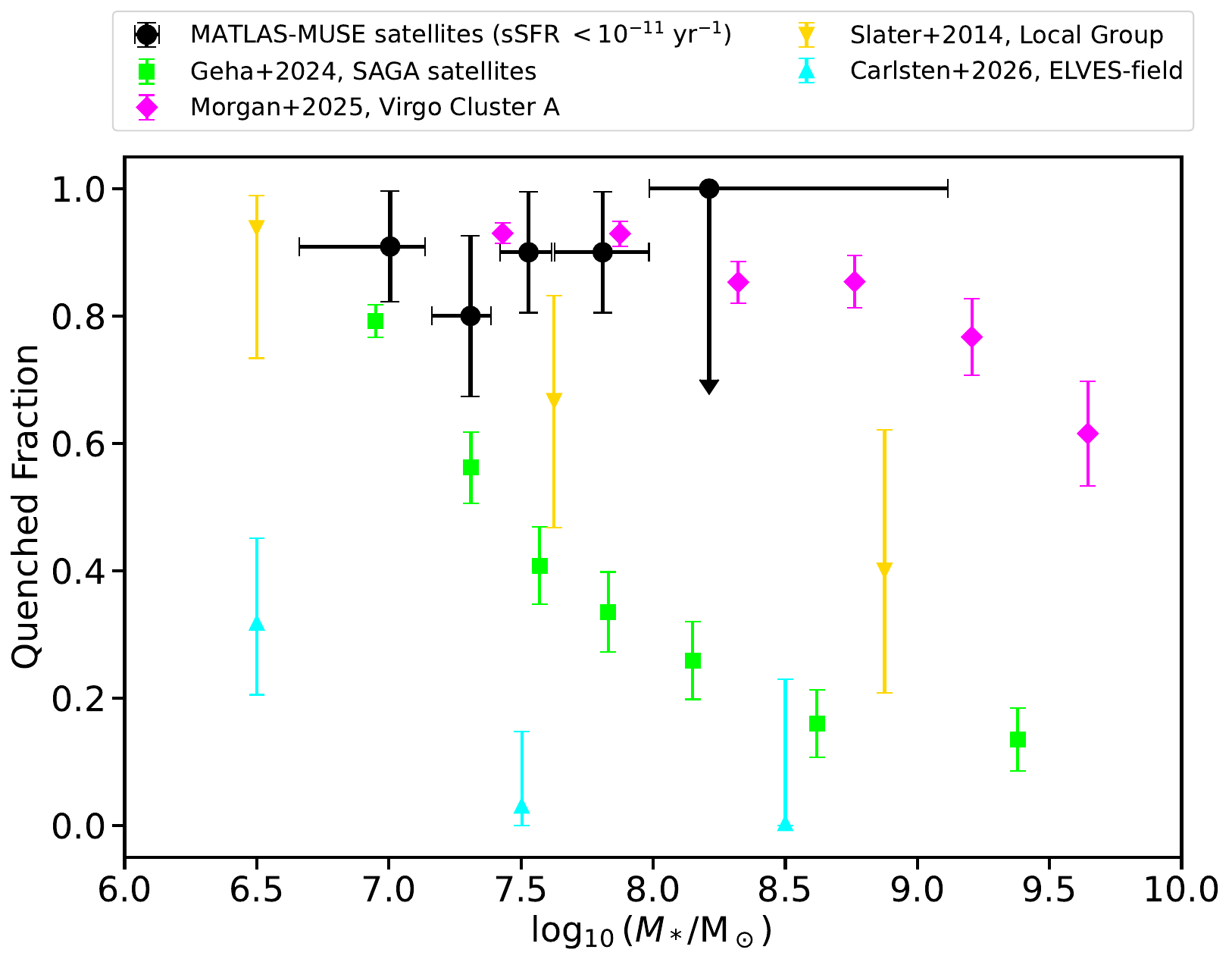}
    \caption{
    Quenched fraction as a function of stellar mass. 
    The quenched fraction based on the $\mathrm{sSFR} < 10^{-11}\,\mathrm{yr^{-1}}$ cut is shown as solid black circles with vertical error bars indicating the standard errors.
    The horizontal error bars indicate the stellar mass range spanned by each bin. 
    We compare our results with the SAGA satellites \citep[green squares;][]{gehaSAGASurveyIV2024}, galaxies with $M_* < 10^{10}\,\mathrm{M_\odot}$ in Virgo Cluster A from NGVS \citep[pink diamonds;][]{morganDeepGalaxyStellar2025}, the Local Group satellites \citep[yellow down triangles;][]{slaterMassDependenceDwarf2014}, and the ELVES field dwarfs \citep[cyan up triangles;][]{carlstenELVESFieldIsolatedDwarf2026}.
    Error bars on the comparison samples are as reported in the respective papers.
    }
    \label{fig:quenched_fraction}
\end{figure}

Fig.~\ref{fig:quenched_fraction} shows the quenched fraction as a function of stellar mass. 
For comparison, we overlay the quenched fractions from the SAGA survey \citep{gehaSAGASurveyIV2024}, which targets satellites around Milky Way analogues; 
the results of \citet{morganDeepGalaxyStellar2025} for galaxies with $M_* < 10^{10}\,\mathrm{M_\odot}$ in the Virgo Cluster from the NGVS; 
the Local Group satellites \citep{slaterMassDependenceDwarf2014}; 
and the ELVES-field dwarf galaxies of \citet{carlstenELVESFieldIsolatedDwarf2026}, which lie outside two virial radii of any massive ($M_* > 10^9\,\mathrm{M_\odot}$) group.

Our sample occupies an intermediate environment between SAGA and the Virgo Cluster A. 
The SAGA hosts span distances of 25--40.75~Mpc, comparable to our MATLAS sample (10--45~Mpc), so the two surveys probe similar volumes and the key difference between them is environmental rather than observational. 
SAGA imposes a strict isolation criterion requiring no bright companion within $1^\circ$ of the host. 
In contrast, out of the 35 assigned hosts of our MATLAS-MUSE satellites, 24 hosts have massive galaxies ($M_* > 10^{10}\,\mathrm{M_\odot}$) within $1^\circ$ and $\pm500\,\mathrm{km\,s^{-1}}$.
Therefore, our MATLAS environment is on average denser than that probed by SAGA, but less dense than the Virgo cluster core.

There is no significant trend between quenched fraction and stellar mass in our sample within the uncertainties. 
This contrasts with the SAGA satellites, which show a clear decline in quenched fraction toward higher stellar masses. 
Our flat trend instead more closely resembles the Virgo Cluster A population of \citet{morganDeepGalaxyStellar2025}, which likewise shows little mass dependence at the low-mass end. 
Previous work has suggested a possible mass threshold for satellite quenching \citep{slaterMassDependenceDwarf2014}. 
Our results suggest that this threshold may increase with environmental density. 
This picture is supported by the overall normalisation of our quenched fraction, which is just slightly lower than that of Virgo Cluster A, 
suggesting even low- to moderate-density environments may already be efficient at quenching dwarf galaxies, offering a hint of how pre-processing operates within groups.

Our result carries two caveats. First, the statistical uncertainty is non-negligible, as each stellar-mass bin contains only about 10 galaxies; firmer conclusions on the mass dependence of quenching in the MATLAS environment will therefore require a larger sample.
Second, all confirmed MATLAS-MUSE satellites are visually classified as dEs, whereas dIrr make up 26.6\% of the parent catalogue \citep{habasNewlyDiscoveredDwarf2020}. 
Only four of the 65 galaxies with measured velocities (${\sim}6\%$) are dIrr, and all four turned out to be background galaxies. 
The scarcity of dIrr is therefore a consequence of the filler nature of the programmes from which much of our sample was drawn. A dE-dominated satellite population is nevertheless expected: the morphology--density relation extends to the dwarf regime, with early-type dwarfs strongly clustered in dense environments \citep{binggeliStudiesVirgoCluster1987} and quenched dwarfs are rare in isolation \citep{gehaSTELLARMASSTHRESHOLD2012}. 
Because dEs are typically more dynamically processed than dIrrs and hence more likely to be quiescent, an under-representation of dIrr among our targets could bias the quenched fraction high. 
However, all four dIrr that we did target are background galaxies, whereas background objects make up only 21\% (14 of 65) of the full sample. 
This suggests that the interloper fraction among the dIrr in the MATLAS catalogue is intrinsically high. 
If so, most of the dIrr missing from our sample would have been rejected as background objects anyway, and any upward bias in the satellite quenched fraction is expected to be modest. 
This inference rests on only four galaxies and should be tested with a larger sample of dIrr.

\subsection{Environmental dependence within the satellite sample}
\label{subsec:host}

Having presented the overall quenched fraction in the MATLAS environment, we investigate whether it varies with host properties, projected phase-space position, or the local density of massive neighbours. 

\begin{figure*}
    \centering
    \includegraphics[width=\textwidth]{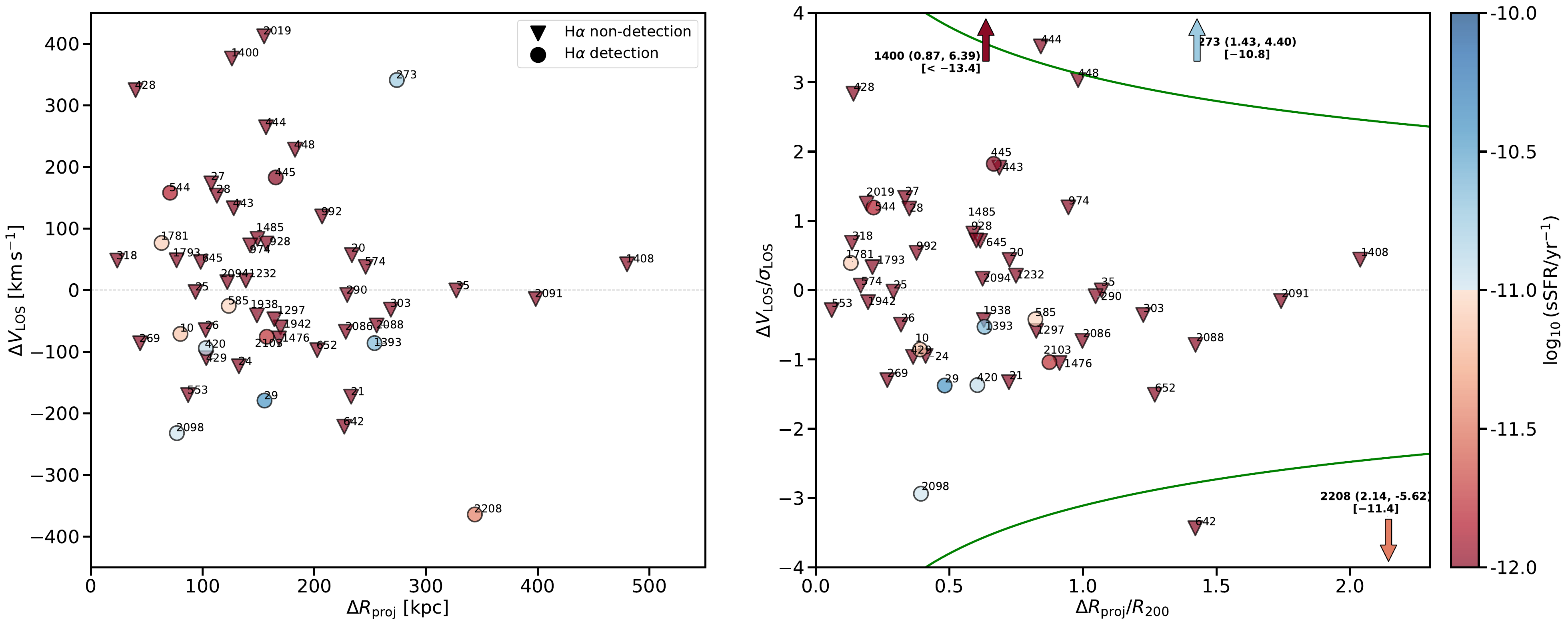}
    \caption{Projected phase-space distribution of the MATLAS-MUSE satellites relative to their assigned host galaxies.
    The left panel shows the projected separation $\Delta R_\mathrm{proj}$ and line-of-sight velocity difference $\Delta V_\mathrm{LOS}$ in physical units, and the right panel shows the same quantities normalised by the host virial radius $R_{200}$ and line-of-sight velocity dispersion $\sigma_\mathrm{LOS}$.
    Circles denote satellites with an H$\alpha$ detection and downward triangles denote non-detections, for which their sSFR is an upper limit.
    The data points are colour-coded by $\log_{10}(\mathrm{sSFR}/\mathrm{yr^{-1}})$, with quiescent satellites marked in red.
    The horizontal dashed black line denotes $\Delta V_\mathrm{LOS} = 0$. 
    In the right panel, the solid green curves give the escape velocity of an NFW halo \citep{navarroUniversalDensityProfile1997}, with each host halo mass derived from its stellar mass using the relation of \citet{behrooziComprehensiveAnalysisUncertainties2010}.
    Three satellites lie outside the plotted range and are shown as arrows, labelled with their coordinates in parentheses and their $\log_{10}$ sSFR in square brackets.
    Each galaxy is labelled with its MATLAS IDs.}
    \label{fig:proj_dist_vs_vel}
\end{figure*}

Fig.~\ref{fig:proj_dist_vs_vel} shows the projected phase-space distribution of our satellite sample, both in physical units and normalised by the virial radius $R_{200}$ and line-of-sight velocity dispersion $\sigma_\mathrm{LOS}$ of the host halo. 
We obtained the host virial mass $M_{200}$ by inverting the stellar-mass--halo-mass relation of \citet{behrooziComprehensiveAnalysisUncertainties2010}, and then computed $R_{200}$ and $\sigma_\mathrm{LOS}$ from $M_{200}$.
In the normalised panel, we overplot the escape velocity of an NFW halo of the same mass \citep{navarroUniversalDensityProfile1997}, assuming a concentration of $c = 10$. 
The three-dimensional escape velocity is divided by $\sqrt{3}$ to give its line-of-sight component. 
The plotted radius is a projected separation and therefore a lower limit on the true three-dimensional radius.

Our MATLAS-MUSE satellites scatter broadly across the projected phase space, extending to $\Delta V_\mathrm{LOS}/\sigma_\mathrm{LOS} = 6.39$ and $\Delta R_\mathrm{proj}/R_{200} = 2.14$. 
Star-forming and quiescent galaxies are mixed throughout, with no apparent segregation between them.

Several quiescent outliers are also present in phase space. 
MATLAS-1408 and 2091 lie beyond $1.5\,R_{200}$, MATLAS-444, 642 and 1400 lie outside the escape velocity curve, and MATLAS-2208 satisfies both criteria. 
Most can be accounted for by their wider environment. 
MATLAS-444, 642 and 2091 occupy denser surroundings with at least three massive members.
Therefore, they may have been quenched by an earlier encounter with another member or by the hot gas of the group potential rather than by their assigned host alone. 
MATLAS-1400 lies in the outskirts of the Virgo cluster. 
This leaves MATLAS-1408 and 2208 as the only two for which the assigned host offers no explanation.

Both are assigned to hosts in sparse surroundings, NGC~4546 and NGC~7710 respectively, and relaxing the host-mass threshold to $\log_{10}(M_*/\mathrm{M_\odot}) > 9$ reveals no closer candidate for either.
In physical units, MATLAS-1408 lies 480~kpc and $42\,\mathrm{km\,s^{-1}}$ from its host, and MATLAS-2208 lies 343~kpc and $-364\,\mathrm{km\,s^{-1}}$ from its own, placing both near the edge of their host halo. 
Whether they are considered field dwarfs depends on the definition adopted.
Under the 1.5~Mpc projected-distance cut of \citet{gehaSTELLARMASSTHRESHOLD2012}, neither would qualify as a field galaxy, whereas under the $2 \times R_\mathrm{vir}$ criterion of ELVES \citep{carlstenELVESFieldIsolatedDwarf2026} both would just cross the threshold.
This matters because quenched dwarfs are rarely found in the field, where most are satellites or former satellites of a massive host, and the handful of genuinely isolated examples known have been discovered over the past decade \citep[e.g.][]{proleQuiescentFractionIsolated2021,caseyDiscoveryRedBacksplash2023}.

Three channels could account for them. 
Backsplash systems have passed within a host virial radius once and are now outbound \citep[e.g.][]{gillEvolutionSubstructureIII2005,knebeLuminositiesBacksplashGalaxies2011}, which suits the positions of our dwarfs at the halo edge.
Cosmic web stripping removes gas during transit through a filament or sheet \citep{benavidesEnvironmentalQuenchingMechanisms2025}, and although neither galaxy lies near a catalogued filament, the passage could have happened in the past.
Internal quenching is also possible and has been invoked to explain a substantial fraction of red field dwarfs \citep{kavirajQuenchingStarFormation2025}. 
We cannot discriminate between these here, so the origins of these two quiescent dwarfs remain an open question.

We noticed that the mixing between star-forming and quiescent deviates from what is found both in denser environments and in the more isolated systems targeted by SAGA.
Projected phase space is an established proxy for the environmental histories of satellites in massive groups and clusters \citep{omanDisentanglingSatelliteGalaxy2013,yoonHistoryStrippingVirgo2017,rheePhasespaceAnalysisGroup2017,smithInvestigatingStellarMass2019}, where the halo of the group or cluster dominates the local potential, so that a position measured with respect to that halo would trace a satellite orbital history.
In view of this, we would expect star-forming satellites to be found preferentially at larger phase-space radii than quiescent ones.
Our result also contrasts with \citet{gehaSAGASurveyIV2024}, who report that star-forming satellites in the SAGA survey lie at systematically larger projected separations from their host than quiescent ones (their fig.~5).

We attribute the discrepancy to the range of environments spanned by the MATLAS hosts.
Our hosts range from isolated galaxies to members of loose groups, and two lie in the outskirts of the Virgo cluster \citep{cappellariATLAS3DProjectVolumelimited2011}.
As discussed in Sec.~\ref{subsec:quenched_fraction}, of the 35 assigned hosts, 24 have a massive companion within $1^\circ$ and $\pm 500\,\mathrm{km\,s^{-1}}$. 
Our sample is therefore more heterogeneous in both host properties and environment, unlike the homogeneous, isolated systems that SAGA selects by construction.
Also, many of our satellites sit in structures loose enough that no single halo dominates.
Hence, a diagram normalised to one assigned host cannot represent the influence of the other group members, of the intragroup medium, or of the larger structures in which these groups are embedded.

A second and separate limitation is statistical.
The phase-space diagnostic is subject to scatter, so a position within it constrains a satellite orbital history only probabilistically \citep{rheePhasespaceAnalysisGroup2017}. 
Therefore, a trend emerges only in an averaged sense, either over many satellites within one rich system or over many comparable systems stacked together.
Neither way lies open.
Our hosts are too varied to be stacked, and we have only five star-forming satellites in total. 
As a result, we cannot establish whether the two populations are genuinely indistinguishable in phase space, and the absence of a trend in Fig.~\ref{fig:proj_dist_vs_vel} should be read as a limitation of both the sample and the diagnostic in this regime rather than as evidence that no trend exists.

To characterise the broader environment directly, rather than through a single assigned host, we also measured the local density of massive galaxies around each satellite.
Following the approach of \citet{cappellariATLAS3DProjectVII2011}, we define the surface density of massive galaxies as $\Sigma_\mathrm{N} = N / \pi r_{\rm N}^2$, where $r_{\rm N}$ is the projected radius enclosing the Nth nearest massive neighbour ($M_*\gtrsim10^{10}\,\mathrm{M_\odot}$) within a line-of-sight velocity cylinder of height 1000 ${\rm km\ s^{-1}}$ ($|\Delta V| < 500\,{\rm km\ s^{-1}}$), again drawing galaxy positions and masses from the HECATE catalogue \citep{kovlakasHeraklionExtragalacticCatalogue2021}.
We chose surface density rather than volume density due to the lack of redshift-independent distance estimates for our dwarf galaxies.
We computed $\Sigma_\mathrm{N}$ for N = 2 and 5 to characterise the local environment on different scales; the resulting values are presented in Table~\ref{tab:everything}.

\begin{figure}
    \centering
    \includegraphics[width=\columnwidth]{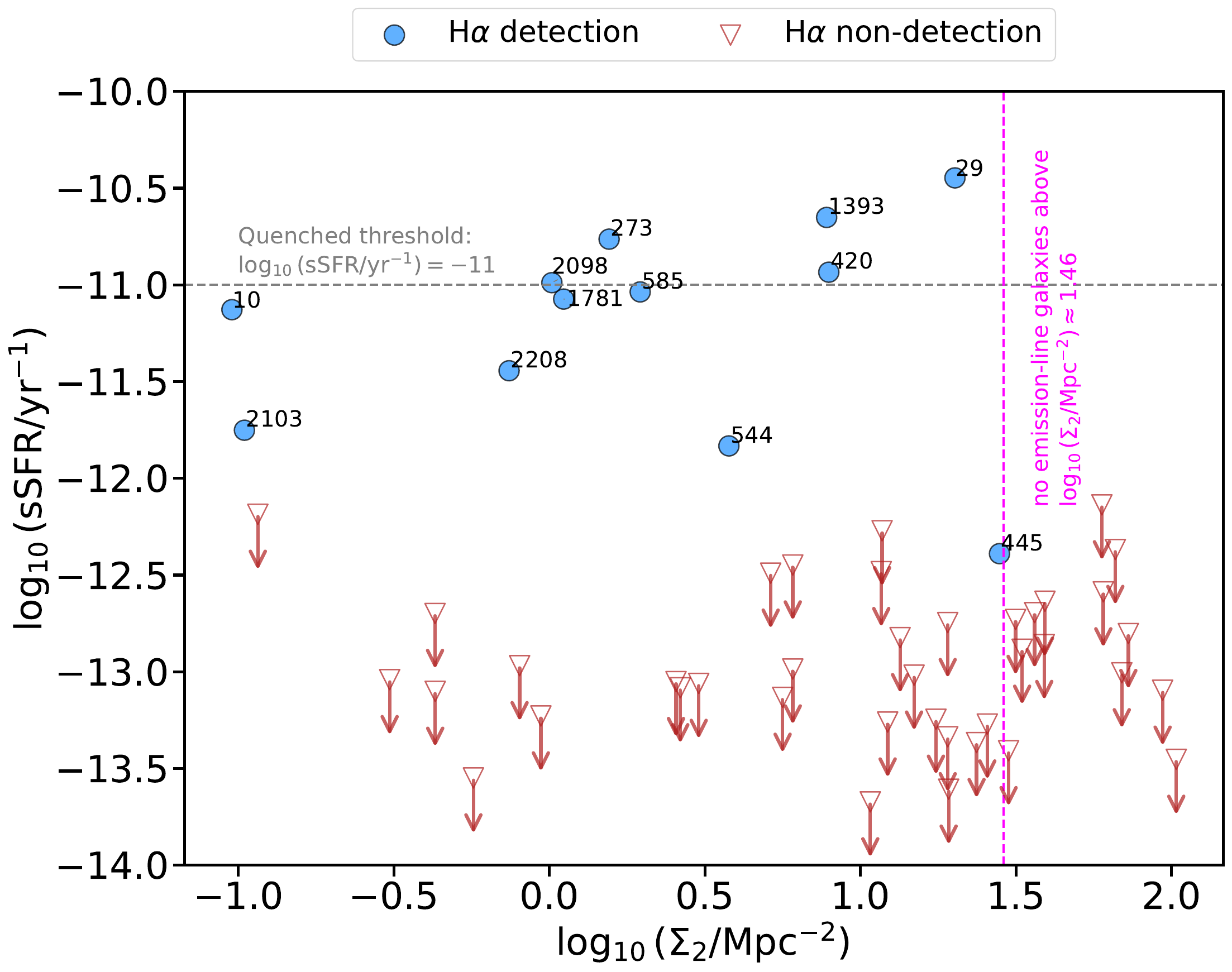}
    \caption{Specific star-formation rate (or $3\sigma$ upper limit) as a function of the surface density of the two nearest massive neighbours, $\Sigma_2$, for the MATLAS-MUSE satellites (circles/triangles). Filled symbols mark H$\alpha$ detections; open symbols with downward arrows mark non-detections. The horizontal dashed line indicates the sSFR threshold used to define quiescent galaxies (Sec.~\ref{subsec:sfa}). The vertical dotted line marks $\log_{10}\Sigma_2 = 1.46$, above which every satellite in our sample has no detectable H$\alpha$, thus no detectable star formation. Each emission-line galaxy is labelled with MATLAS IDs.}
    \label{fig:sigma2_ssfr}
\end{figure}

Kolmogorov--Smirnov (KS) tests comparing the local densities of the active and quiescent subsamples yield no significant variations at any of the spatial scales probed ($p=0.34$ and $0.64$ for $\log_{10}\Sigma_2$ and $\log_{10}\Sigma_5$, respectively).
However, if we restrict our attention to $\Sigma_2$, we reveal a more specific pattern.
Fig.~\ref{fig:sigma2_ssfr} shows the sSFR (or $3\sigma$ upper limit) of each MATLAS-MUSE satellite as a function of $\log_{10}\Sigma_2$.
Below $\log_{10}\Sigma_2 \approx 1.46$, emission-line and non-emission-line satellites are thoroughly mixed across the full range of densities probed, down to the lowest values in our sample.
Above that value, every satellite lacks detectable H$\alpha$ emission.

We performed a permutation test on the sample.
Given the overall detection rate of 12 in 51, the probability of the 13 highest-$\Sigma_2$ satellites all being non-detections by chance is approximately 2\%.
Repeating the test with the sSFR-based classification, where only 5 of the 51 satellites are star-forming, gives 22\%.
We caution against reading these two numbers as conflicting evidence. 
The sSFR-based test divides an already small sample into a subsample of five, and the accompanying loss of statistical power is more than sufficient to account for the difference without any change in the underlying effect. 
We further note that the density threshold was empirical rather than fixed in advance, so the quoted probability could be biased and should be treated as indicative.

We also checked whether the pattern might instead trace stellar mass. The high-$\Sigma_2$ satellites span almost the full mass range of the sample, $6.72 \lesssim \log_{10}(M_*/\mathrm{M_\odot}) \lesssim 8.12$, so a purely mass-driven explanation is unlikely to account for it. 
Taken together, these results are suggestive rather than conclusive, but they point towards quenching becoming more efficient in the densest local environments we probe, while remaining far from universal at more moderate densities.

Finally, we consider the gas morphologies. 
We exclude the four galaxies with the lowest sSFR from this comparison, as their H$\alpha$ emission is far weaker than that of the rest of the emission-line sample and they are therefore unlikely to be comparable in gas content.
Among the remainder, those classified as extended or mildly offset tend to occupy larger radii in the normalised phase space than the centrally concentrated ones. Taken at face value this would suggest that offset morphologies arise preferentially among the less environmentally processed systems. With only two galaxies in the central category, however, we regard this as suggestive only and draw no conclusion from it. We find no corresponding pattern between gas morphology and local surface density.

In summary, our statistical power to isolate subtle environmental trends is limited by the sample size, with 51 satellites of which 12 show detected H$\alpha$ emission. We find no significant difference between the quiescent and star-forming populations when evaluated against host stellar mass or projected phase-space position, and none in the full distributions of local surface density. The one suggestive signal is the absence of any H$\alpha$ detection among the satellites at the highest $\Sigma_2$.

\section{Conclusions}
\label{sec:conclusion}
In this paper, we present an integral-field spectroscopic study of dwarf satellite galaxies drawn from the MATLAS dwarf catalogue, which contains dwarfs around local ETGs in low-to intermediate-density environment.
Our goal is to characterise the ionised gas properties, quenching status, and morphology of these dwarfs, and to relate them to their host and group environment. 
We observed 74 dwarf galaxies with VLT/MUSE and obtained successful velocity measurements for 65 of them, of which 51 are confirmed as satellites within our targeted MATLAS environment, and 14 are background galaxies. Our main results are as follows:

\begin{enumerate}
    \item Using the full-galaxy coverage of our IFS survey, we detect H$\alpha$ emission down to low surface-brightness levels and derive total star-formation rates that require no aperture correction.
    The star-forming gas is frequently offset from and/or more extended than the stellar body, with 15 of the 21 emission-line galaxies in our sample falling in this category, a configuration that single-aperture spectroscopy would systematically miss.
    \item We find that $\sim$79\% of the MATLAS dwarf galaxies with MUSE-measured velocities lie within the 10--45 Mpc volume targeted by the survey, lower than the $\sim$91\% estimated by \citet{habasNewlyDiscoveredDwarf2020} from 292 candidates with velocity measurements.
    For the majority of galaxies with detected emission lines, the source of ionisation is consistent with star formation, as verified using the BPT diagnostic (Sec.~\ref{subsec:ionising_mechanisms}).
    \item The MATLAS-MUSE satellites have a quenched fraction of $\sim$90\% (sSFR $< 10^{-11}\,\mathrm{yr^{-1}}$), placing them between the SAGA and Virgo Cluster environments (Sec.~\ref{subsec:quenched_fraction}).
    \item The morphology and kinematics of the star-forming gas in satellites and background galaxies are tentatively distinct: the background galaxies are all extended/mildly offset and show ordered velocity gradients consistent with disc structure.
    However, the two samples differ in stellar mass, distance, and environment, and these differences are tied to how the background galaxies enter the sample, so we will need a comparison sample matched in stellar mass and distance before we can attribute any differences to environment. (Sec.~\ref{subsec:sf_gas_kin}).
    \item The satellite and background samples both follow the star-forming main sequence and the mass–metallicity relation, with the exception of MATLAS-1486 and 2209.
    \item We find no significant trend between the star-forming and quiescent populations in either projected phase-space position or local galaxy density within the satellite sample (Sec.~\ref{subsec:host}).
    The one suggestive signal is that all 13 satellites above $\log_{10}\Sigma_2 \approx 1.46$ lack detectable H$\alpha$, which a permutation test places at a chance probability of approximately 2\%. We caution that this threshold was read from the data rather than fixed in advance, and that the pattern does not extend to the larger-scale tracer $\Sigma_5$.
    \item Those classified as extended or mildly offset tend to occupy larger radii in the normalised phase space than the centrally concentrated ones. However, with only six galaxies, we are not able to draw a conclusive interpretation.
\end{enumerate}

Confirming the physical mechanisms driving quenching and the observed gas morphologies will require spatially resolved star formation histories and higher continuum S/N, while a larger sample spanning more homogeneous host environments will be needed to establish more firmly whether the trends (and non-trends) reported here hold more generally.

\section*{Acknowledgements}

Based on observations collected at the European Southern Observatory under ESO programmes 0103.B-0635, 106.21A1, 108.2214, 109.22ZV, 109.22ZW, 110.23QF, 111.24KK, 111.24KF, 111.24KC, 112.25GP, 112.25GM, and 113.26D4 (PI: Marleau).
KJD acknowledges support from the Science and Technology Facilities Council (STFC) through an Ernest Rutherford Fellowship (grant number ST/W003120/1). 
R.H. acknowledges support from the project “INAF-EDGE” (Large Grant 12-2022, P.I. L. Hunt) and the INAF “Astrofisica Fondamentale” GO-grant 2024 n. 12 (P.I. M. Cantiello).
S.L. acknowledges support from the National Research Foundation of Korea (NRF) grant funded by the Korea government (MSIT) (RS-2025-23524824; RS-2026-25475101).
M.P. is supported by the Academy of Finland grant No. 347089.

\section*{Data Availability}

The reduced MUSE datacubes are available from the ESO Science Archive Facility under the programme IDs listed in the Acknowledgements. The derived catalogue of integrated and spatially resolved galaxy properties underlying this article, including the values presented in Table~\ref{tab:everything}, will be shared on reasonable request to the corresponding author.



\bibliographystyle{mnras}
\bibliography{real}




\appendix

\section{Data tables}

In Table~\ref{tab:everything}, we summarise the properties of the 65 dwarfs with reliable velocity measurements studied in this work. 
In Table~\ref{tab:metal}, we list the gaseous metallicity of the 21 emission-line galaxies derived in Sec.~\ref{subsec:metal}, together with stellar metallicity and average stellar age reported by \citet{heestersRadialVelocitiesStellar2023} and \citet{mullerDwarfGalaxiesMATLAS2025} for reference.
In Table~\ref{tab:Halpha_Rx}, we list the $R_\mathrm{H\alpha,5}$, $R_\mathrm{H\alpha,50}$ and $R_\mathrm{H\alpha,90}$ derived in Sec.~\ref{subsec:sf_gas_morph} to quantify the morphology of star-forming gas in the emission-line galaxies.


\onecolumn
\begin{landscape}
\begin{longtable}[c]{@{}lcccccccccccc@{}}
\caption{Properties of the 65 dwarf galaxies with reliable velocity measurements studied in this work. Column descriptions: (1) MATLAS dwarf ID; (2) right ascension, in degrees; (3) declination, in degrees; (4) assigned host, based on the minimum phase-space separation between the satellite and candidate massive hosts; (5) distance of the assigned host, if present. If no host could be assigned, the distance is instead derived from the dwarf recessional velocity via Hubble–Lemaître law; (6) emission-line flag (1 if emission lines are detected, 0 otherwise); (7) background flag (1 if the dwarf lies outside the ATLAS$^\mathrm{3D}$ targeted range, 0 otherwise); (8) stellar radial velocity, measured from the continuum; (9) gas radial velocity, measured from emission lines; (10) stellar mass of the dwarf galaxy; (11) specific star formation rate, derived from the dust-corrected H$\alpha$ flux, dust correction described in Sec.~\ref{subsec:dust}; (12) and (13) surface density of massive galaxies for $N=2,5$, defined in Sec.~\ref{subsec:host}.}
\label{tab:everything}\\
\toprule
ID & RA & DEC & Host & Distance & Em & Bkg & $V_\mathrm{star}$ & $V_\mathrm{gas}$ & $\log_{10}(M_*/M_\odot)$ & $\log_{10}(\mathrm{sSFR}/\mathrm{yr}^{-1})$ & $\log_{10}(\Sigma_2/\mathrm{Mpc}^{-2})$ & $\log_{10}(\Sigma_5/\mathrm{Mpc}^{-2})$ \\
 & [deg] & [deg] & & [Mpc] & & & [$\mathrm{km\,s^{-1}}$] & [$\mathrm{km\,s^{-1}}$] & & & & \\
(1) & (2) & (3) & (4) & (5) & (6) & (7) & (8) & (9) & (10) & (11) & (12) & (13) \\\midrule
\endfirsthead
\multicolumn{12}{c}%
{{\bfseries Table \thetable\ continued from previous page}} \\
\toprule
ID & RA & DEC & Host & Distance & Em & Bkg & $V_\mathrm{star}$ & $V_\mathrm{gas}$ & $\log_{10}(M_*/M_\odot)$ & $\log_{10}(\mathrm{sSFR}/\mathrm{yr}^{-1})$ & $\log_{10}(\Sigma_2/\mathrm{Mpc}^{-2})$ & $\log_{10}(\Sigma_5/\mathrm{Mpc}^{-2})$ \\
 & [deg] & [deg] & & [Mpc] & & & [$\mathrm{km\,s^{-1}}$] & [$\mathrm{km\,s^{-1}}$] & & & & \\
(1) & (2) & (3) & (4) & (5) & (6) & (7) & (8) & (9) & (10) & (11) & (12) & (13) \\\midrule
\endhead
\bottomrule
\endfoot
\endlastfoot
10 & 18.795 & -1.472 & NGC0448 & 29.4 & 1 & 0 & $1851.3 \pm 9.1$ & $1855.7 \pm 0.5$ & 8.26 & $-11.13 \pm 0.01$ & -1.02 & -0.87  \\
19 & 19.559 & 2.904 & NGC0467 & 73.5 & 0 & 1 & $5584.7 \pm 39.2$ &  & 7.95 & $<-12.98$ & 0.26 & -0.39  \\
20 & 19.584 & 3.433 & NGC0474 & 30.2 & 0 & 0 & $2399.8 \pm 13.7$ &  & 7.00 & $<-12.48$ & 1.07 & -0.09  \\
21 & 19.594 & 3.328 & NGC0474 & 30.2 & 0 & 0 & $2169.9 \pm 19.9$ &  & 7.03 & $<-12.27$ & 1.07 & -0.06  \\
24 & 19.848 & 3.240 & NGC0474 & 30.2 & 0 & 0 & $2219.2 \pm 3.8$ &  & 7.30 & $<-12.69$ & 1.56 & -0.00  \\
25 & 19.859 & 3.360 & NGC0474 & 30.2 & 0 & 0 & $2340.0 \pm 14.8$ &  & 7.38 & $<-12.80$ & 1.86 & -0.04  \\
26 & 19.930 & 3.247 & NGC0474 & 30.2 & 0 & 0 & $2278.0 \pm 22.4$ &  & 7.12 & $<-12.59$ & 1.78 & 0.00  \\
27 & 20.062 & 3.617 & NGC0474 & 30.2 & 0 & 0 & $2516.2 \pm 8.3$ &  & 7.18 & $<-12.64$ & 1.59 & -0.11  \\
28 & 20.119 & 3.609 & NGC0474 & 30.2 & 0 & 0 & $2496.2 \pm 9.3$ &  & 7.29 & $<-12.73$ & 1.50 & -0.10  \\
29 & 20.147 & 3.146 & NGC0474 & 30.2 & 1 & 0 & $2161.5 \pm 10.7$ & $2163.7 \pm 1.8$ & 7.28 & $-10.45 \pm 0.05$ & 1.30 & 0.06  \\
33 & 20.385 & 3.671 & PGC004919 & 100.2 & 0 & 1 & $6898.1 \pm 16.5$ &  & 7.96 & $<-12.36$ & 0.77 & -0.53  \\
34 & 20.396 & 3.564 & PGC005005 & 139.7 & 1 & 1 & $9982.1 \pm 18.3$ & $9986.4 \pm 1.1$ & 8.35 & $-10.80 \pm 0.09$ & -0.96 & -0.77  \\
35 & 20.495 & 3.971 & NGC0520 & 27.8 & 0 & 0 & $2161.3 \pm 12.6$ &  & 7.14 & $<-12.49$ & 0.71 & -0.13  \\
218 & 42.999 & -1.175 & PGC010877 & 100.8 & 0 & 1 & $6983.1 \pm 9.1$ &  & 9.47 & $<-13.23$ & 0.95 & 0.95  \\
222 & 43.166 & -1.160 & NGC1132 & 90.4 & 0 & 1 & $6848.6 \pm 2.9$ &  & 8.52 & $<-13.31$ & 1.21 & 0.97  \\
223 & 43.179 & -1.327 &  & 59.3 & 1 & 1 & $4183.1 \pm 11.2$ & $4153.1 \pm 0.9$ & 8.24 & $-10.06 \pm 0.02$ & -1.11 & -0.93  \\
269 & 48.605 & -2.924 & NGC1253 & 20.9 & 0 & 0 & $1623.2 \pm 11.5$ &  & 6.66 & $<-12.19$ & -0.94 & -0.78  \\
273 & 48.910 & -2.951 & NGC1266 & 29.5 & 1 & 0 & $2489.2 \pm 13.4$ & $2535.9 \pm 1.7$ & 7.09 & $-10.76 \pm 0.02$ & 0.19 & 0.06  \\
290 & 49.511 & -1.653 & NGC1289 & 35.0 & 0 & 0 & $2827.1 \pm 8.5$ &  & 7.75 & $<-12.70$ & -0.37 & -0.21  \\
300 & 49.952 & -2.309 & NGC1298 & 93.3 & 0 & 1 & $6481.7 \pm 3.3$ &  & 8.53 & $<-13.01$ & 0.19 & 0.25  \\
303 & 50.062 & -1.713 & NGC1289 & 35.0 & 0 & 0 & $2803.3 \pm 11.5$ &  & 7.92 & $<-13.55$ & -0.24 & -0.35  \\
313 & 71.631 & -5.241 & NGC1659 & 62.2 & 1 & 1 & $4704.8 \pm 10.8$ & $4719.3 \pm 1.1$ & 7.88 & $-10.65 \pm 0.05$ & 0.42 & 0.49  \\
318 & 72.107 & -3.873 & PGC016060 & 36.6 & 0 & 0 & $2816.5 \pm 10.0$ &  & 7.16 & $<-12.45$ & 0.78 & 0.16  \\
323 & 72.613 & -3.614 & PGC016138 & 60.8 & 1 & 1 & $4486.5 \pm 4.6$ & $4491.1 \pm 1.0$ & 8.29 & $-10.79 \pm 0.02$ & 1.28 & 1.02  \\
324 & 72.673 & -3.829 & PGC1065831 & 63.0 & 1 & 1 & $4565.9 \pm 42.3$ & $4562.6 \pm 0.8$ & 8.04 & $-10.63 \pm 0.02$ & 1.09 & 1.13  \\
420 & 133.360 & -2.509 & NGC2690 & 26.6 & 1 & 0 & $1880.1 \pm 10.2$ & $1884.5 \pm 1.4$ & 7.42 & $-10.93 \pm 0.01$ & 0.90 & 1.00  \\
428 & 133.669 & -3.109 & NGC2695 & 32.7 & 0 & 0 & $2158.9 \pm 9.8$ &  & 7.57 & $<-13.10$ & 1.97 & 1.40  \\
429 & 133.741 & -2.939 & NGC2695 & 32.7 & 0 & 0 & $1723.8 \pm 47.6$ &  & 6.72 & $<-12.14$ & 1.78 & 1.31  \\
443 & 134.194 & -3.253 & NGC2699 & 27.0 & 0 & 0 & $1957.8 \pm 7.1$ &  & 7.56 & $<-12.86$ & 1.59 & 1.28  \\
444 & 134.209 & -2.915 & NGC2699 & 27.0 & 0 & 0 & $2089.3 \pm 4.4$ &  & 7.55 & $<-13.61$ & 1.28 & 1.49  \\
445 & 134.216 & -3.260 & NGC2698 & 29.4 & 1 & 0 & $2043.6 \pm 10.8$ & $2043.2 \pm 2.7$ & 7.56 & $-12.39 \pm 0.04$ & 1.45 & 1.18  \\
448 & 134.276 & -3.342 & NGC2699 & 27.0 & 0 & 0 & $2052.8 \pm 6.0$ &  & 7.10 & $<-12.75$ & 1.28 & 1.14  \\
544 & 145.123 & 5.231 & NGC2962 & 33.6 & 1 & 0 & $2118.8 \pm 6.5$ & $2117.0 \pm 1.8$ & 7.50 & $-11.83 \pm 0.05$ & 0.58 & -0.50  \\
553 & 145.422 & -3.732 & NGC2974 & 22.8 & 0 & 0 & $1721.0 \pm 22.5$ &  & 8.16 & $<-13.04$ & -0.51 & -0.48  \\
574 & 146.115 & -3.305 & NGC2974 & 22.8 & 0 & 0 & $1929.3 \pm 7.9$ &  & 7.63 & $<-13.10$ & -0.37 & -0.39  \\
578 & 146.210 & 0.144 & PGC027921 & 92.5 & 1 & 1 & $6433.7 \pm 7.3$ & $6425.0 \pm 1.3$ & 8.16 & $-10.39 \pm 0.02$ & 0.25 & -0.43  \\
585 & 146.455 & -0.547 & IC0560 & 25.3 & 1 & 0 & $1844.4 \pm 13.8$ & $1822.5 \pm 0.9$ & 7.43 & $-11.04 \pm 0.04$ & 0.29 & -0.11  \\
642 & 153.137 & 3.708 & NGC3156 & 22.4 & 0 & 0 & $1124.6 \pm 8.3$ &  & 7.32 & $<-13.25$ & 1.24 & -0.68  \\
645 & 153.347 & 3.310 & NGC3156 & 22.4 & 0 & 0 & $1392.1 \pm 7.8$ &  & 6.81 & $<-12.37$ & 1.82 & -0.42  \\
652 & 153.633 & 3.367 & NGC3156 & 22.4 & 0 & 0 & $1248.9 \pm 6.2$ &  & 8.12 & $<-13.45$ & 2.02 & -0.62  \\
829 & 164.234 & 9.499 & PGC032935 & 154.9 & 1 & 1 & $10408.9 \pm 14.8$ & $10376.2 \pm 1.4$ & 8.25 & $-10.19 \pm 0.04$ & 0.34 & 0.37  \\
928 & 169.832 & 2.792 & NGC3630 & 30.6 & 0 & 0 & $1556.6 \pm 4.2$ &  & 8.09 & $<-12.99$ & 0.78 & -0.58  \\
974 & 170.459 & 2.945 & NGC3641 & 27.0 & 0 & 0 & $1833.3 \pm 5.2$ &  & 7.43 & $<-13.34$ & 1.28 & -0.79  \\
992 & 170.723 & 3.248 & NGC3640 & 26.7 & 0 & 0 & $1434.3 \pm 9.8$ &  & 7.97 & $<-13.02$ & 1.17 & -0.60  \\
1232 & 184.177 & 6.689 & NGC4215 & 22.7 & 0 & 0 & $2085.4 \pm 12.9$ &  & 7.39 & $<-12.88$ & 1.52 & 1.06  \\
1297 & 184.761 & 5.098 & NGC4255 & 30.0 & 0 & 0 & $1929.8 \pm 4.9$ &  & 8.41 & $<-13.37$ & 1.37 & 1.53  \\
1393 & 189.905 & -4.815 & NGC4602 & 36.1 & 1 & 0 & $2453.9 \pm 42.1$ & $2452.5 \pm 1.5$ & 7.82 & $-10.65 \pm 0.01$ & 0.89 & -0.11  \\
1400 & 190.212 & 7.931 & NGC4623 & 17.4 & 0 & 0 & $2163.9 \pm 2.3$ &  & 7.96 & $<-13.41$ & 1.48 & 0.81  \\
1408 & 190.296 & -5.098 & NGC4546 & 14.3 & 0 & 0 & $1096.0 \pm 10.6$ &  & 7.33 & $<-13.08$ & 0.42 & 0.37  \\
1476 & 191.530 & -3.269 & NGC4691 & 18.2 & 0 & 0 & $1047.4 \pm 8.1$ &  & 8.04 & $<-13.23$ & -0.03 & 0.30  \\
1485 & 191.706 & 2.713 & NGC4624 & 15.5 & 0 & 0 & $979.5 \pm 7.4$ &  & 7.99 & $<-13.67$ & 1.03 & 0.85  \\
1486 & 191.706 & -2.501 &  & 64.1 & 1 & 1 & $4471.7 \pm 9.0$ & $4487.1 \pm 0.5$ & 8.84 & $-10.77 \pm 0.01$ & -0.89 & -0.85  \\
1781 & 212.800 & -5.104 & NGC5493 & 38.6 & 1 & 0 & $2784.5 \pm 11.2$ & $2772.2 \pm 0.8$ & 7.80 & $-11.07 \pm 0.02$ & 0.05 & -0.12  \\
1793 & 213.411 & -3.335 & NGC5506 & 27.2 & 0 & 0 & $1867.5 \pm 12.8$ &  & 7.61 & $<-13.01$ & 1.84 & -0.28  \\
1938 & 225.138 & 2.230 & NGC5806 & 23.3 & 0 & 0 & $1307.8 \pm 13.1$ &  & 8.49 & $<-13.05$ & 0.41 & 0.64  \\
1942 & 225.219 & 1.405 & NGC5813 & 31.7 & 0 & 0 & $1895.3 \pm 20.4$ &  & 9.11 & $<-13.06$ & 0.48 & 0.41  \\
2019 & 226.334 & 1.813 & NGC5846 & 25.1 & 0 & 0 & $2161.0 \pm 3.6$ &  & 7.98 & $<-13.27$ & 1.41 & 0.88  \\
2086 & 226.866 & 1.365 & NGC5845 & 29.0 & 0 & 0 & $1382.4 \pm 8.2$ &  & 7.75 & $<-13.26$ & 1.09 & 0.89  \\
2088 & 226.897 & 1.994 & NGC5839 & 22.8 & 0 & 0 & $1171.9 \pm 4.6$ &  & 6.99 & $<-12.82$ & 1.13 & 0.45  \\
2091 & 227.012 & 2.235 & NGC5845 & 29.0 & 0 & 0 & $1435.6 \pm 5.6$ &  & 7.83 & $<-13.13$ & 0.75 & 0.90  \\
2094 & 238.312 & 0.710 & NGC6010 & 22.1 & 0 & 0 & $2050.9 \pm 7.6$ &  & 7.63 & $<-12.97$ & -0.10 & -0.41  \\
2098 & 238.764 & 0.466 & NGC6010 & 22.1 & 1 & 0 & $1815.6 \pm 36.3$ & $1805.7 \pm 1.3$ & 7.35 & $-10.99 \pm 0.02$ & 0.01 & -0.35  \\
2103 & 239.084 & 6.188 & NGC6017 & 30.3 & 1 & 0 & $1740.4 \pm 8.2$ & $1720.0 \pm 1.5$ & 7.51 & $-11.75 \pm 0.06$ & -0.98 & -0.88  \\
2208 & 354.341 & -3.248 & NGC7710 & 36.4 & 1 & 0 & $2227.7 \pm 27.4$ & $2242.9 \pm 3.0$ & 6.95 & $-11.44 \pm 0.18$ & -0.13 & -0.50  \\
2209 & 354.414 & -2.948 &  & 237.7 & 1 & 1 & $16626.4 \pm 8.5$ & $16641.3 \pm 0.7$ & 9.24 & $-10.67 \pm 0.02$ & -2.22 & -2.09  \\* \bottomrule
\end{longtable}


\end{landscape}

\twocolumn

\begin{table}
\caption{Metallicity of the galaxies with detected emission lines. Column description: (1) MATLAS dwarf ID; (2) and (3) gaseous metallicity calculated in Sec.~\ref{subsec:metal} using O3N2 and N2, respectively. The metallicity is evaluated only if all diagnostic lines have S/N> 3 and O3N2/N2 falls within the valid range; (4) and (5) the metallicity and age of the stellar population are reported by \citet{heestersRadialVelocitiesStellar2023} or \citet{mullerDwarfGalaxiesMATLAS2025}. The uncertainties reported by \citet{heestersRadialVelocitiesStellar2023}
are asymmetric. The values listed here are the mean of their upper and lower uncertainties.}
\label{tab:metal}
\begin{center}
\setlength{\tabcolsep}{2pt}       
\small                            
\begin{tabular}{@{}lcccc@{}}
\toprule
ID & gaseous metallicity & gaseous metallicity & stellar metallicity & Age [Gyr] \\
 & $12+\log_{10}(\mathrm{O/H})$ & $12+\log_{10}(\mathrm{O/H})$ & M/H &  \\
 & (O3N2) & (N2) &  &  \\
(1) & (2) & (3) & (4) & (5) \\
\midrule
10 & $8.34 \pm 0.03$ & $8.42 \pm 0.05$ & $-1.25 \pm 0.02$ & $8.80 \pm 0.30$ \\
29 &  & $8.13 \pm 0.07$ & $-1.62 \pm 0.12$ & $9.20 \pm 1.95$ \\
34 & $8.28 \pm 0.04$ & $8.24 \pm 0.08$ &  &  \\
223 &  & $8.13 \pm 0.07$ & $-1.71 \pm 0.15$ & $9.60 \pm 2.00$ \\
273 &  &  & $-1.71 \pm 0.12$ & $12.40 \pm 1.40$ \\
313 &  &  & $-2.12 \pm 0.15$ & $8.80 \pm 3.20$ \\
323 & $8.43 \pm 0.03$ & $8.42 \pm 0.05$ & $-1.33 \pm 0.09$ & $9.00 \pm 1.70$ \\
324 & $8.37 \pm 0.03$ & $8.39 \pm 0.05$ & $-1.48 \pm 0.07$ & $13.20 \pm 1.15$ \\
420 & $8.20 \pm 0.04$ & $8.17 \pm 0.07$ & $-1.76 \pm 0.11$ & $8.60 \pm 1.80$ \\
445 &  &  & $-1.44 \pm 0.06$ & $11.00 \pm 1.95$ \\
544 & $8.28 \pm 0.04$ & $8.34 \pm 0.06$ & $-1.79 \pm 0.12$ & $9.90 \pm 2.40$ \\
578 & $8.21 \pm 0.04$ & $8.21 \pm 0.08$ & $-2.07 \pm 0.15$ & $6.20 \pm 3.80$ \\
829 & $8.28 \pm 0.03$ & $8.23 \pm 0.06$ & $-1.77 \pm 0.13$ & $6.60 \pm 1.95$ \\
1393 & $8.21 \pm 0.04$ & $8.16 \pm 0.07$ & $-1.56 \pm 0.07$ & $9.40 \pm 1.25$ \\
1486 & $8.32 \pm 0.03$ & $8.32 \pm 0.06$ & $-1.57 \pm 0.10$ & $11.50 \pm 1.75$ \\
1781 &  & $8.01 \pm 0.08$ & $-2.10 \pm 0.11$ & $7.30 \pm 2.20$ \\
2098 & $8.40 \pm 0.03$ & $8.21 \pm 0.07$ & $-1.68 \pm 0.10$ & $10.30 \pm 1.75$ \\
2103 &  &  & $-1.69 \pm 0.12$ & $11.30 \pm 2.35$ \\
2208 &  &  &  &  \\
2209 & $8.30 \pm 0.03$ & $8.30 \pm 0.06$ &  &  \\
\bottomrule
\end{tabular}%
\end{center}

\end{table}

\begin{table}
\caption{$R_\mathrm{H\alpha,5}$, $R_\mathrm{H\alpha,50}$ and $R_\mathrm{H\alpha,90}$ of the MATLAS-MUSE galaxies with detected emission lines computed in Sec.~\ref{subsec:sf_gas_morph}. Columns description: (1) MATLAS dwarf ID; (2) Apparent $R_\mathrm{eff}$ from \citet{poulainStructureMorphologyMATLAS2021}; (3) Physical $R_\mathrm{eff}$ derived from the apparent $R_\mathrm{eff}$ and assumed distance; (4) $R_\mathrm{H\alpha,5}$; (5) $R_\mathrm{H\alpha,50}$; (6) $R_\mathrm{H\alpha,90}$.}
\label{tab:Halpha_Rx}
\begin{center}
    \resizebox{\columnwidth}{!}{%
    \begin{tabular}{@{}llllll@{}}
    \toprule
    ID & Apparent $R_\mathrm{eff}$ & Physical $R_\mathrm{eff}$ & $R_\mathrm{H\alpha,5}$ & $R_\mathrm{H\alpha,50}$ & $R_\mathrm{H\alpha,90}$ \\ 
     & {[}‘’{]} & {[}kpc{]} & {[}$R_\mathrm{eff}${]} & {[}$R_\mathrm{eff}${]} & {[}$R_\mathrm{eff}${]} \\
    (1) & (2) & (3) & (4) & (5) & (6) \\ \midrule
        10 & 4.45 & 0.57 & 0.07 & 0.25 & 0.58 \\
        29 & 7.59 & 1.14 & 0.18 & 0.69 & 1.06 \\
        34 & 4.07 & 2.82 & 0.17 & 0.57 & 1.10 \\
        223 & 9.80 & 2.82 & 0.50 & 1.12 & 1.39 \\
        273 & 6.27 & 1.10 & 0.40 & 1.09 & 1.83 \\
        313 & 6.41 & 2.10 & 0.57 & 1.39 & 2.38 \\
        323 & 4.86 & 1.51 & 0.14 & 0.80 & 1.13 \\
        324 & 4.10 & 1.30 & 0.16 & 0.70 & 1.31 \\
        420 & 4.56 & 0.60 & 0.22 & 0.98 & 1.44 \\
        445 & 4.06 & 0.57 & 0.13 & 0.39 & 0.64 \\
        544 & 5.44 & 0.80 & 0.20 & 0.41 & 0.62 \\
        578 & 6.09 & 2.71 & 0.13 & 0.70 & 1.93 \\
        585 & 11.68 & 1.47 & 0.41 & 0.73 & 0.92 \\
        829 & 3.86 & 2.77 & 0.34 & 0.89 & 1.42 \\
        1393 & 4.80 & 0.82 & 0.09 & 0.35 & 0.70 \\
        1486 & 9.08 & 2.82 & 0.22 & 0.86 & 1.37 \\
        1781 & 5.75 & 1.10 & 1.07 & 1.35 & 1.59 \\
        2098 & 4.27 & 0.46 & 0.16 & 0.63 & 1.07 \\
        2103 & 14.25 & 1.70 & 0.03 & 0.20 & 0.46 \\
        2208 & 4.08 & 0.63 & 0.09 & 0.30 & 0.75 \\
        2209 & 7.17 & 8.26 & 0.24 & 0.65 & 1.23 \\
    \bottomrule
    \end{tabular}%
    }    
\end{center}
\end{table}




\twocolumn[%
  \section{Spectra for MATLAS-1781}
  \vspace{0.5\baselineskip}
  \centering
  {\includegraphics[width=\textwidth]{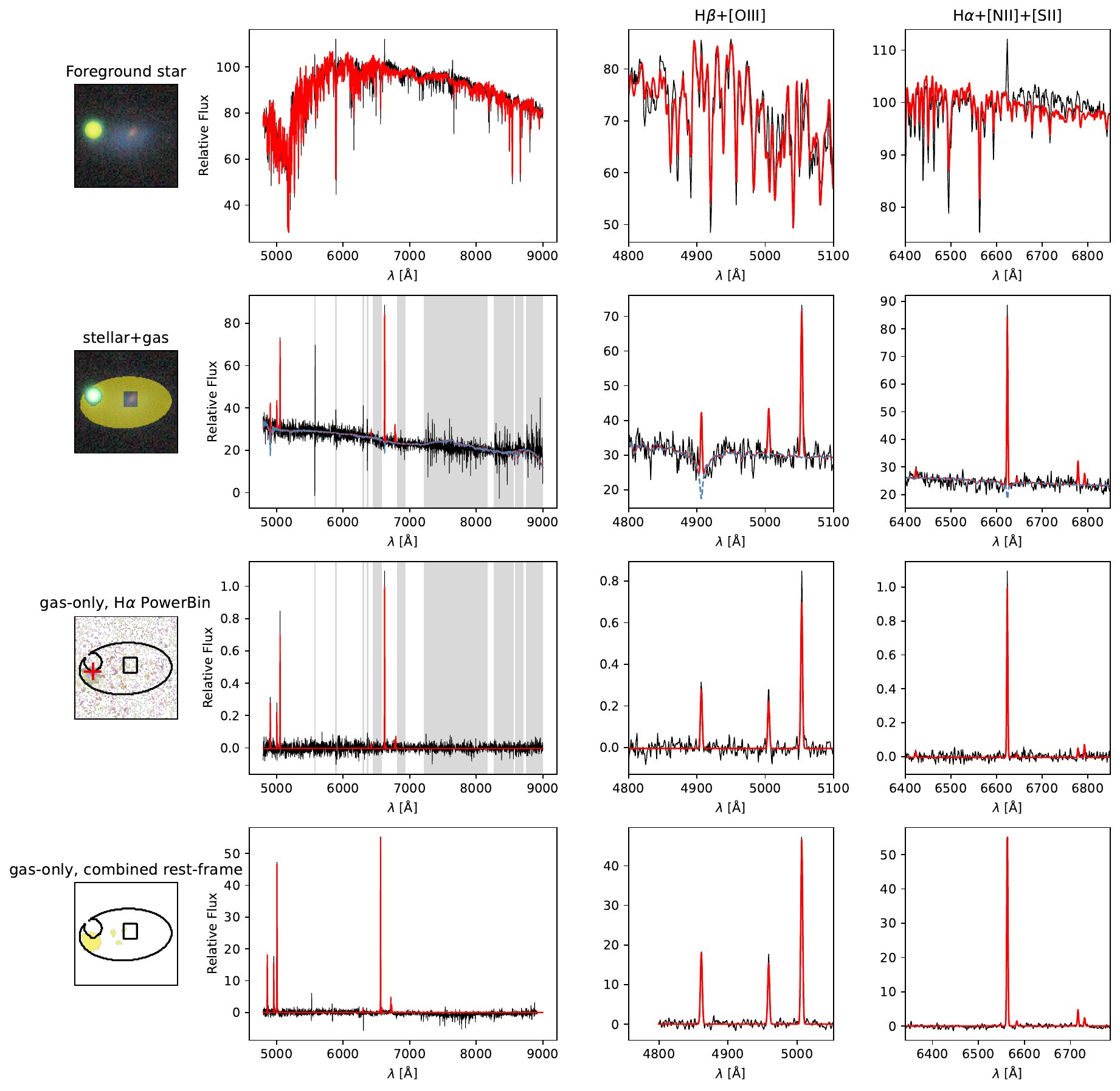}}
  \captionof{figure}{Similar to Figs.~\ref{fig:demo_spec_high_SN} and~\ref{fig:demo_spec_low_SN}, but for MATLAS-1781 and with an additional row for the foreground star spectrum and an additional column to show the full spectra. The area in which we extract the foreground star spectrum is indicated with the green circle overlaid on the DESI Legacy Imaging Surveys image. The gray regions in the spectra were manually masked out due to residual sky emission. In the foreground star spectrum, note the emission line at $\sim 6620$ \AA, caused by blending with gas H$\alpha$ emission from MATLAS-1781.}
  \label{fig:1781}
  \vspace{0.5\baselineskip}
]

\twocolumn[%
    \section{Integrated gas spectra of low sSFR galaxies}
    \vspace{0.5\baselineskip}
    \centering
    {\includegraphics[width=\textwidth]{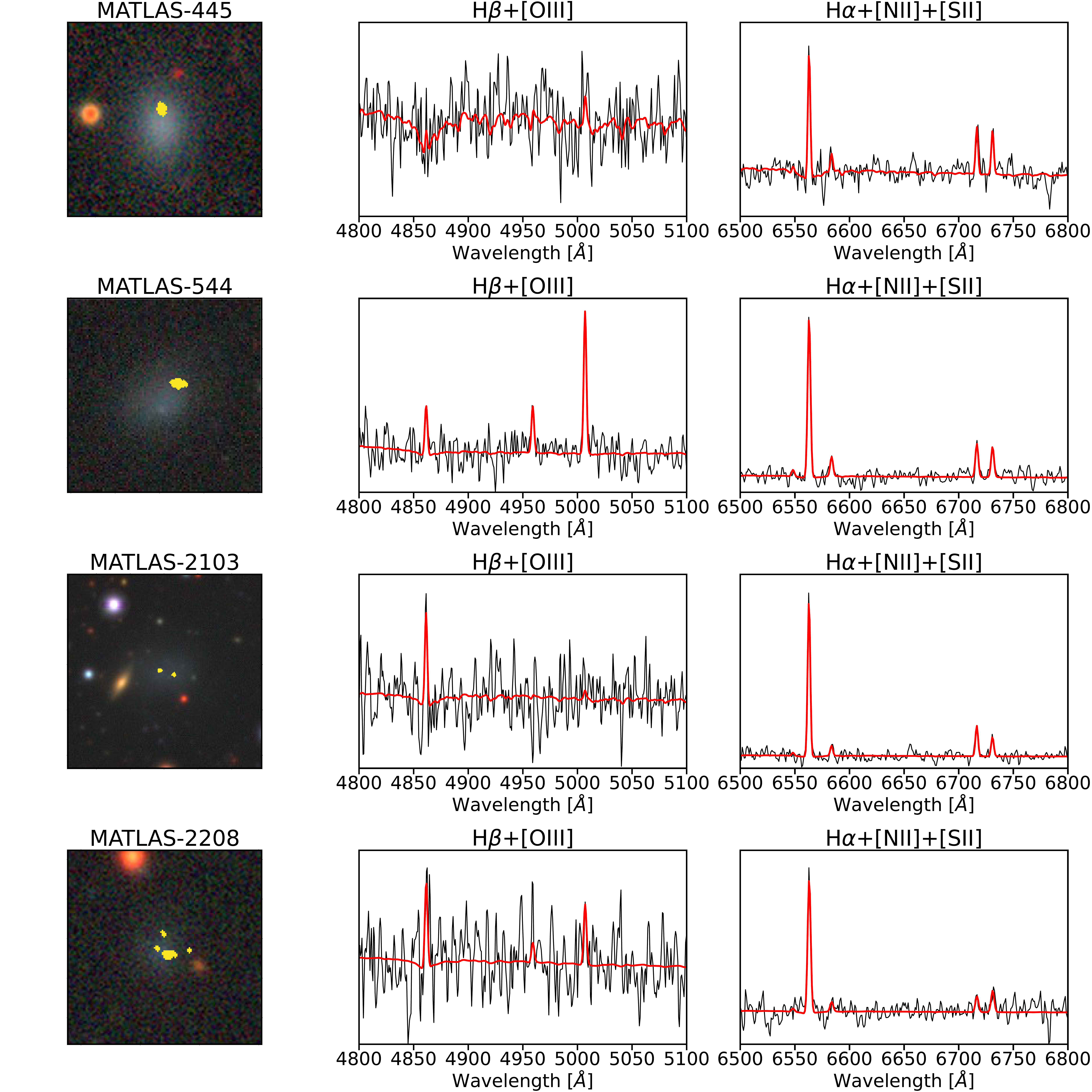}}
    \captionof{figure}{Integrated gas spectra of MATLAS-445, 544, 2103, and 2208 extracted using the combined gas bin. 
    Left column: Region of combined gas bin overlaid on the optical image from the DESI Legacy Imaging Surveys \citep{deyOverviewDESILegacy2019}.
    Middle column: the section of the spectra featuring the H$\beta$ and {[OIII]} lines.
    Right column: the section of the spectra featuring H$\alpha$, {[NII]} and {[SII]} lines.
    The observed gas spectra are shown in black, with the best-fitting model in red. These galaxies are highlighted because they exhibit low SFRs and show significant noise in the blue end of the spectrum.}
    \label{fig:poor_hbeta_spec}
    \vspace{0.5\baselineskip}
]

\section{H$\alpha$ intensity and velocity maps}
\label{appendix:cutout}

This appendix presents the H$\alpha$ intensity and velocity maps for the
emission-line galaxies not shown in Fig.~\ref{fig:cutout}. Fig.~\ref{fig:cutout_sat}
covers the remaining MATLAS-MUSE satellites and Fig.~\ref{fig:cutout_bkg} the
background galaxies.

\begin{figure*}
    \centering
    \includegraphics[width=\textwidth]{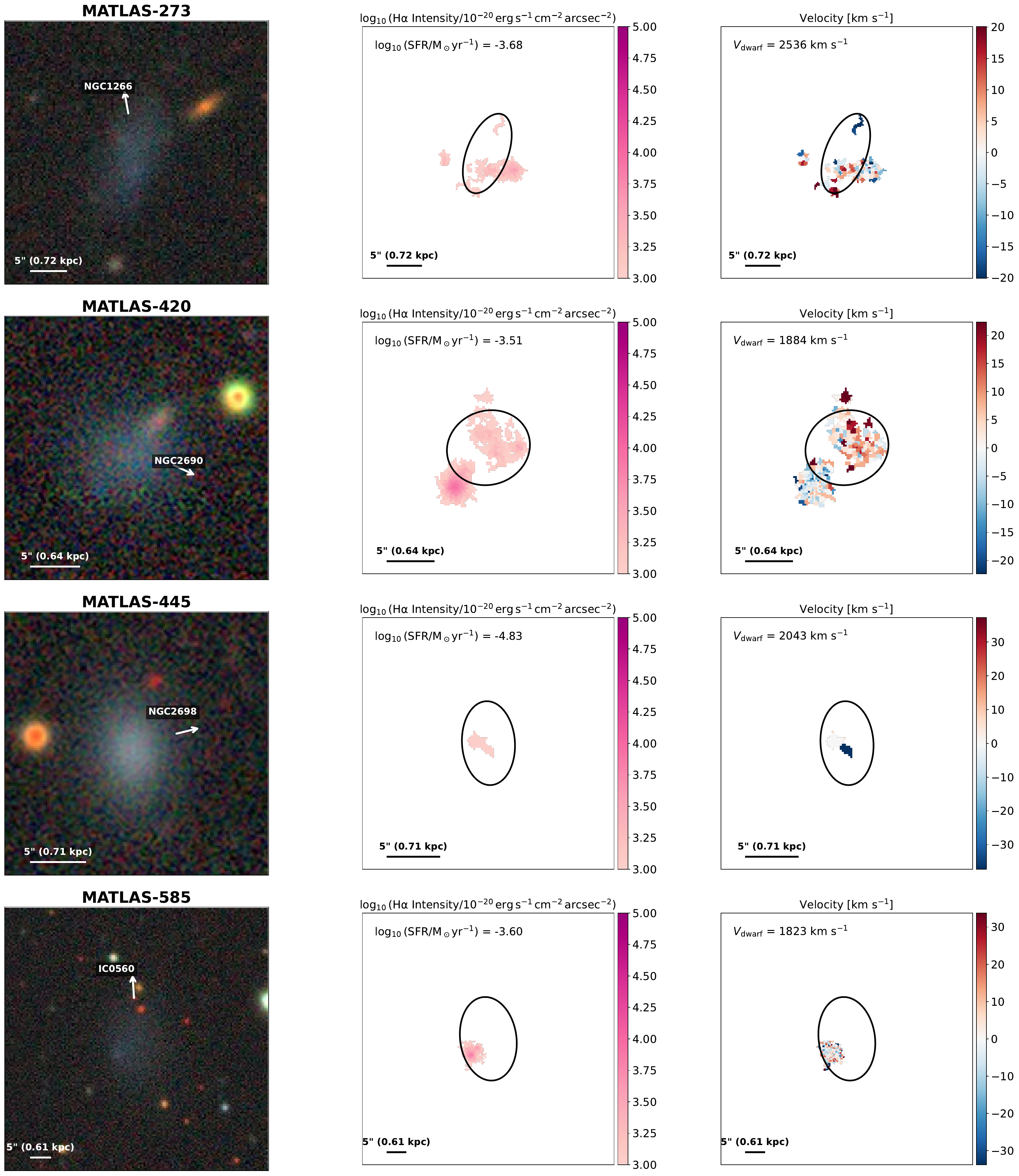}
    \caption{As Fig.~\ref{fig:cutout}, but for the remaining MATLAS-MUSE satellites with detected H$\alpha$ emission.}
    \label{fig:cutout_sat}
\end{figure*}

\begin{figure*}
    \centering
    \includegraphics[width=\textwidth]{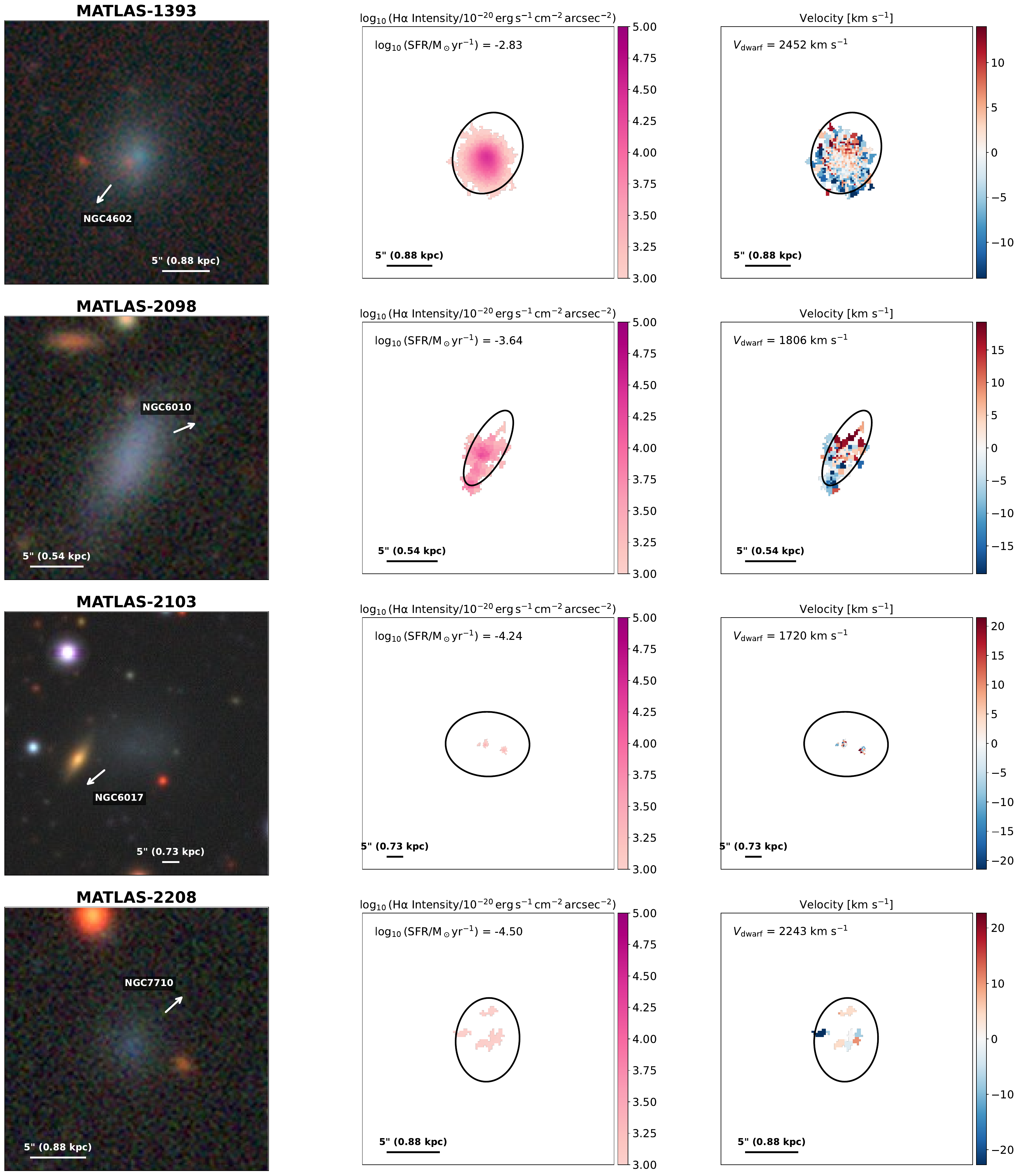}
    \contcaption{}
\end{figure*}

\begin{figure*}
    \centering
    \includegraphics[width=\textwidth]{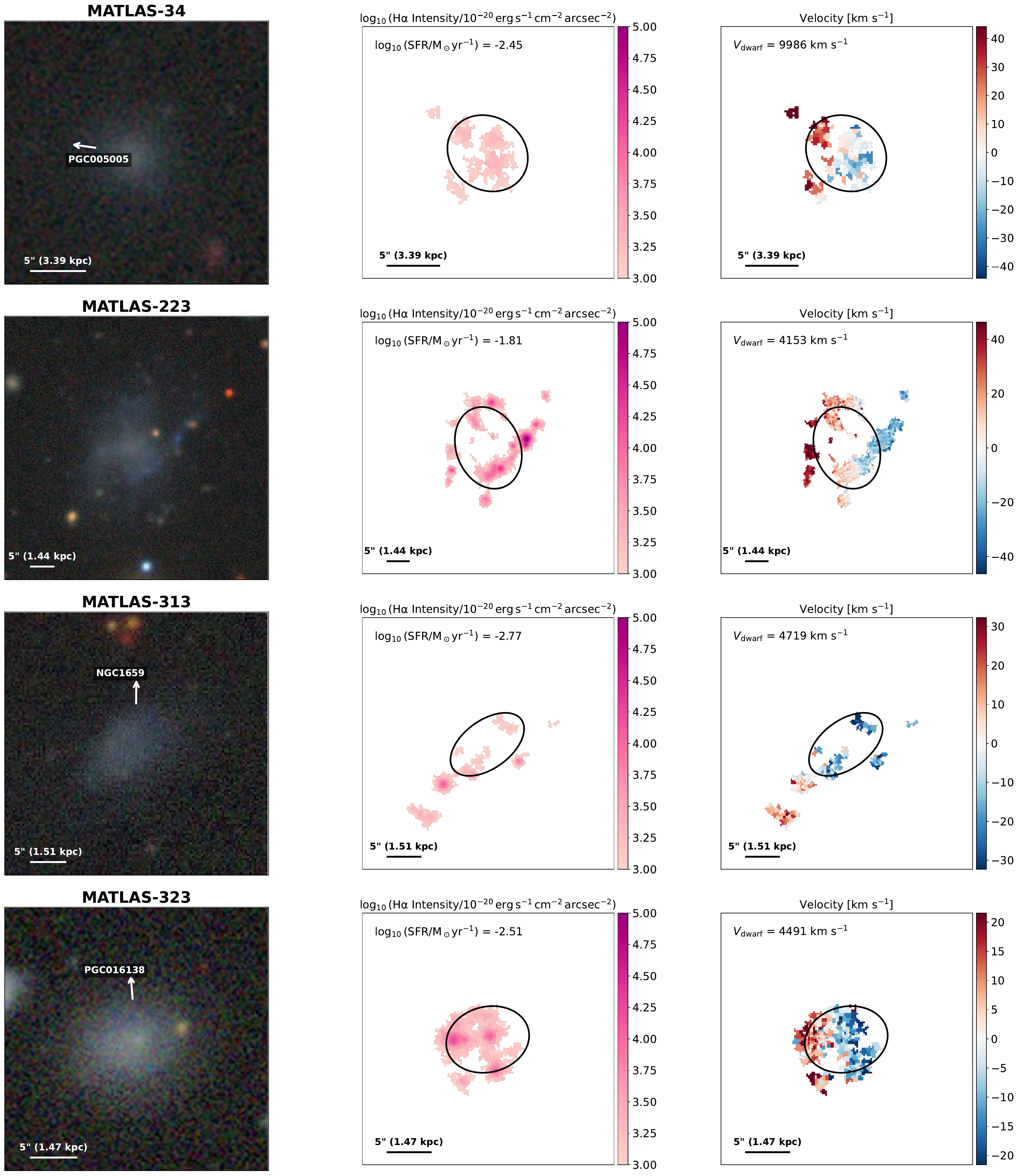}
    \caption{As Fig.~\ref{fig:cutout}, but for the MATLAS-MUSE background galaxies with detected H$\alpha$ emission.}
    \label{fig:cutout_bkg}
\end{figure*}

\begin{figure*}
    \centering
    \includegraphics[width=\textwidth]{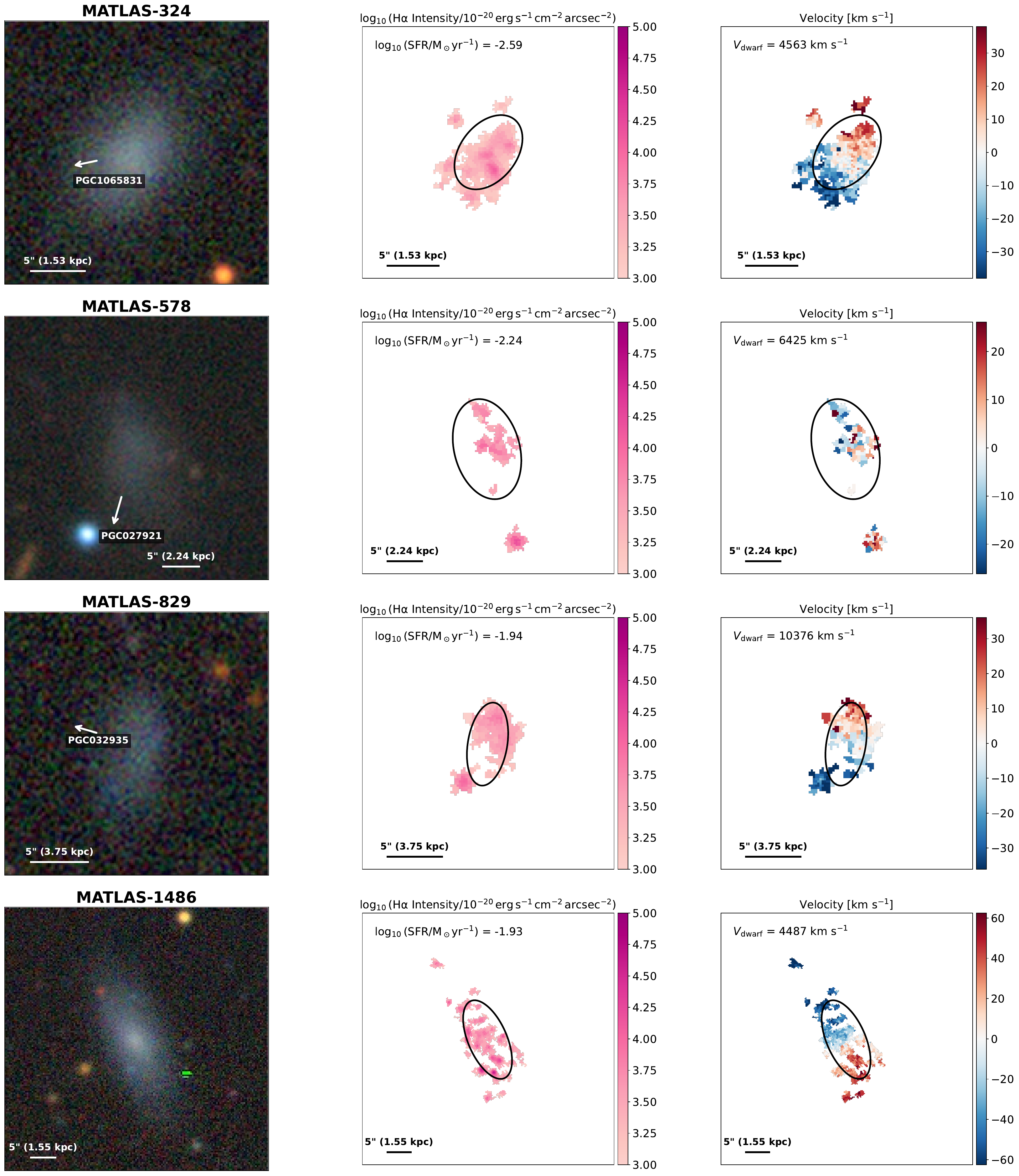}
    \contcaption{}
\end{figure*}

\begin{figure*}
    \centering
    \includegraphics[width=\textwidth]{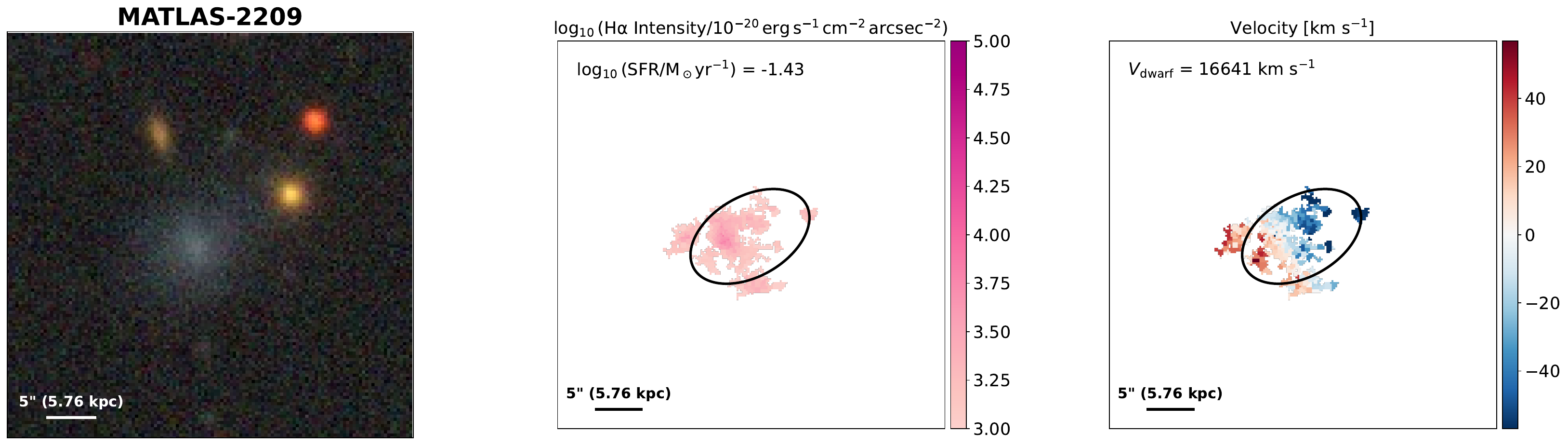}
    \contcaption{}
\end{figure*}

\bsp	
\label{lastpage}
\end{document}